\documentclass[letterpaper]{article}
\usepackage[preprint]{aaai2027}
\usepackage[hyphens]{url}
\usepackage{graphicx}
\usepackage{natbib}
\usepackage{caption}
\usepackage{makecell}
\usepackage{booktabs}
\usepackage{multirow}
\usepackage{amssymb}
\usepackage{amsmath}
\usepackage[table]{xcolor}
\usepackage{tabularx}
\usepackage{array}
\newcolumntype{Y}{>{\centering\arraybackslash}X}

\title{Efficient yet Effective: \\
    Visual Document Retrieval via Plug-and-Play Reconstructive Late Interaction}
\author{
    Song-Liang~Pan\textsuperscript{\rm 1},
    Chun~Yang\textsuperscript{\rm 1}\corresponding,
    Chao~Dong\textsuperscript{\rm 1},
    Da-Han~Wang\textsuperscript{\rm 2},
    Xiaobin~Zhu\textsuperscript{\rm 1},
    Xu-Cheng~Yin\textsuperscript{\rm 1}
}
\affiliations{
    \textsuperscript{\rm 1}University of Science and Technology Beijing, Beijing 100083, China\\
    \textsuperscript{\rm 2}Xiamen University of Technology, Xiamen 361024, Fujian, China\\
    pansl@xs.ustb.edu.cn, chunyang@ustb.edu.cn, dongchao@xs.ustb.edu.cn\\
    wangdh@xmut.edu.cn, zhuxiaobin@ustb.edu.cn, xuchengyin@ustb.edu.cn
}

\begin{document}
\maketitle
\pagestyle{plain}
\thispagestyle{plain}

\begin{abstract}
	Multi-vector visual document retrieval (VDR) models use late interaction for fine-grained query--page matching, but dense page-token storage and corpus-wide MaxSim are costly. Recent work uses sparse autoencoders (SAEs) to encode dense token embeddings as sparse codes and performs final late-interaction scoring directly in the sparse space, reducing corpus storage and per-comparison cost. However, corpus-wide token scoring remains expensive, and tight sparsity budgets distort the token similarities used for ranking. We find that the codes preserve enough relevance information for candidate retrieval. Decoding the same codes before MaxSim consistently improves final ranking. Motivated by these findings, we introduce Reconstructive Late Interaction (ReLI), a plug-and-play framework for frozen multi-vector VDR backbones. ReLI replaces dense corpus embeddings with sparse page-token codes and retrieves candidate pages through a page-level sparse index, reducing storage and avoiding corpus-wide token-level scoring. It reconstructs only the candidate page tokens for MaxSim reranking with the original dense query tokens, limiting reconstruction and Dense MaxSim to the candidate set. We further introduce a recovery-oriented SAE training strategy that combines boundary-adaptive supervision with an evidence-guided reconstruction loss to improve reconstruction under the sparsity budgets used at inference and emphasize page tokens that contribute most to query--page matching. Experiments with four backbones on ViDoRe V1/V2 and the full English subset of MIRACL-VISION show that ReLI retains retrieval quality close to the uncompressed baseline while reducing storage and retrieval latency, with both savings growing with embedding dimension.
\end{abstract}

\begin{links}
    \link{Code}{https://github.com/FFFFFFUN/ReLI}
\end{links}

\section{Introduction}
\label{sec:introduction}
Visual document retrieval (VDR) retrieves query-relevant pages from document collections for applications such as retrieval-augmented generation~\cite{yu2025visrag,li2026regionrag} and long-document understanding~\cite{chen2025svrag,shi2026urag}. Multi-vector VDR models such as \mbox{ColPali}~\cite{faysse2025colpali} extend ColBERT-style late interaction~\cite{colbert} to document images, retaining multiple dense token embeddings per page and using MaxSim for fine-grained query--page matching. These representations preserve detailed page evidence, but storing dense page-token embeddings and applying MaxSim across the corpus become costly at scale. Recent VDR backbones use 1,024--4,096-dimensional token embeddings, further increasing storage and matching costs~\cite{nemotron,argus}.

\begin{figure*}[t]
	\centering
	\includegraphics[width=\textwidth]{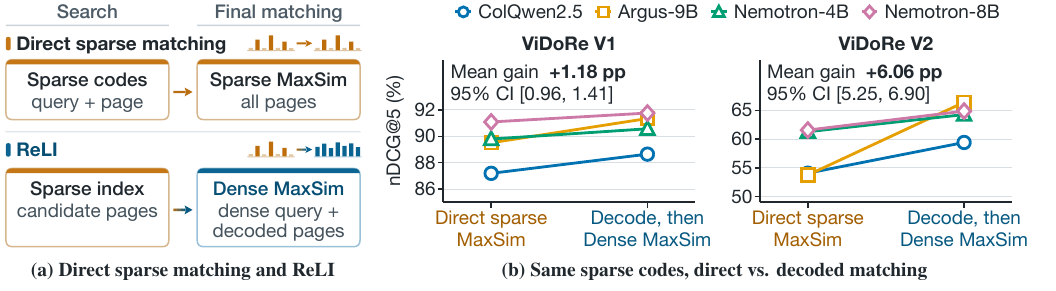}
	\caption{\looseness=-1\relax
		Direct sparse matching and ReLI.
		(a) Direct sparse matching scores sparse query and page codes with full-corpus Sparse MaxSim; ReLI uses sparse candidate retrieval followed by MaxSim over reconstructed page tokens and the original dense query tokens.
		(b) With the same sparse query and page codes from ReLI's SAE, decoding both sides before MaxSim improves nDCG@5 over direct sparse matching across all four backbones on ViDoRe V1/V2; equal-weight mean gains and 95\% CIs are shown.
	}
	\label{fig:sp_roles}
\end{figure*}

Efficient VDR methods prune or merge page tokens to reduce the number of stored embeddings per page~\cite{light_colpali,docpruner,prune_then_merge}. Dense late-interaction systems in text retrieval combine token-vector compression with approximate scoring to select candidates for dense reranking~\cite{colbertv2,plaid}. SSR~\cite{SSR} uses a sparse autoencoder (SAE)~\cite{SAE,TopKSAE} to map dense token embeddings to sparse codes and computes final page scores directly in the sparse space, reducing corpus storage and per-comparison cost. Its final token-level scoring still requires comparisons across the corpus, and tight sparsity budgets distort the token similarities used for ranking. As shown in Figure~\ref{fig:sp_roles}(b), decoding the same fixed sparse codes before MaxSim consistently improves final ranking across all evaluated backbone--suite pairs. We further find that the sparse codes preserve enough relevance information for candidate retrieval. These observations motivate using sparse codes for candidate retrieval and reconstructed page-token embeddings for final matching.

To realize this design, we introduce \textbf{Re}constructive \textbf{L}ate \textbf{I}nteraction (ReLI). ReLI stores sparse token-level SAE codes in place of dense page-token embeddings to reduce corpus storage and uses a page-level sparse index to narrow the corpus before final token-level scoring. It then decodes page-token codes only for shortlisted pages and reranks the reconstructed page tokens against the original dense query tokens with MaxSim. This limits decoding and Dense MaxSim to the shortlist while improving final matching over direct sparse scoring. ReLI operates on embeddings from frozen multi-vector VDR backbones and leaves the VDR encoder and MaxSim scoring rule unchanged. We further develop a recovery-oriented SAE training strategy that combines boundary-adaptive supervision with Evidence-Guided Reconstruction Loss (EGR-Loss) to improve reconstruction under tight sparsity budgets and give greater weight to page tokens that contribute more strongly to query--page matching. Across four backbones on ViDoRe V1 and V2, ReLI remains within 1.24 nDCG@5 points of the uncompressed baseline while delivering $3.4\times$--$38.9\times$ storage compression and $5.0\times$--$36.1\times$ speedups. In a larger-scale evaluation on the full English subset of MIRACL-VISION, it remains within 0.24 points of the uncompressed baseline and outperforms \mbox{1-bit} PLAID by 0.63 points with 59.1\% less storage and lower retrieval latency. Our main contributions are as follows:
\begin{itemize}
	\item We show that SAE codes remain effective for candidate retrieval under tight sparsity budgets, and that decoding the same codes before MaxSim consistently improves final ranking across all backbone--suite pairs.
	
	\item We introduce ReLI, a plug-and-play framework for frozen multi-vector VDR backbones that uses sparse codes for corpus access and reconstructs only shortlisted page tokens for Dense MaxSim, retaining near-baseline quality with substantially lower storage and latency.
	
	\item We develop a recovery-oriented SAE training strategy that combines boundary-adaptive supervision with EGR-Loss and consistently improves retrieval quality over standard SAE training under tight sparsity budgets.
\end{itemize}

\section{Related Work}
\label{sec:related_work}

\noindent\textbf{Visual document retrieval.}\enspace
VDR systems directly encode document images with vision-language models (VLMs), preserving visual and structural evidence that text extraction~\cite{zhang2023spm,zhang2024roeds,liang2024layoutformer} may lose~\cite{dse-emnlp2024,yu2025visrag,faysse2025colpali}. Single-vector retrievers represent each page with one global embedding for compact indexing~\cite{dse-emnlp2024,yu2025visrag}. Multi-vector retrievers such as ColPali instead retain page-token embeddings and apply ColBERT-style late interaction for fine-grained matching~\cite{faysse2025colpali,colbert}. Recent multi-vector VDR models increasingly use higher-dimensional token embeddings~\cite{nemotron,argus,ops_colqwen3_4b,webAI-ColVec1}. With many tokens per page, higher dimensionality further raises corpus storage and MaxSim cost.

\noindent\textbf{Efficient multi-vector retrieval.}\enspace
Efficient multi-vector retrieval reduces the token set or the cost of storing and accessing it. VDR methods prune or merge page tokens~\cite{light_colpali,docpruner,prune_then_merge}. ColBERTv2 compresses dense token vectors with centroid residuals, while PLAID uses centroid-based pruning to limit decompression and final scoring~\cite{colbertv2,plaid}. Sparse retrieval methods use inverted indexes: SPLADE learns one vector per query or document, SLIM refines sparse scores to approximate late interaction, and SPLATE generates candidates sparsely while retaining a compressed ColBERTv2 index for MaxSim reranking~\cite{splade,slim,splate}. ReLI reconstructs candidate page-token embeddings from stored sparse codes without a separate compressed dense index.

\noindent\textbf{Sparse autoencoders for retrieval.}\enspace
Sparse autoencoders (SAEs) learn sparse latent codes by reconstructing dense representations~\cite{SAE,huben2024sparse,TopKSAE}; in vision, reconstruction objectives and expert-based local priors also aid dense prediction~\cite{lian2026diffusion,sun2025lpmoe}. \citet{kang-etal-2025-interpret} augment the reconstruction objective with score-distribution supervision for retrieval and interpretation, while CL-SR and SPLARE construct one sparse vector per query or document from SAE latent features~\cite{park-etal-2025-decoding,splare}. SSR~\cite{SSR} instead retains token-level SAE codes and performs final late-interaction scoring directly in the sparse space. ReLI decodes the page-token codes of shortlisted pages before final MaxSim scoring.

\section{Method}
\label{sec:method}

\begin{figure*}[t]
	\centering
	\includegraphics[width=\textwidth]{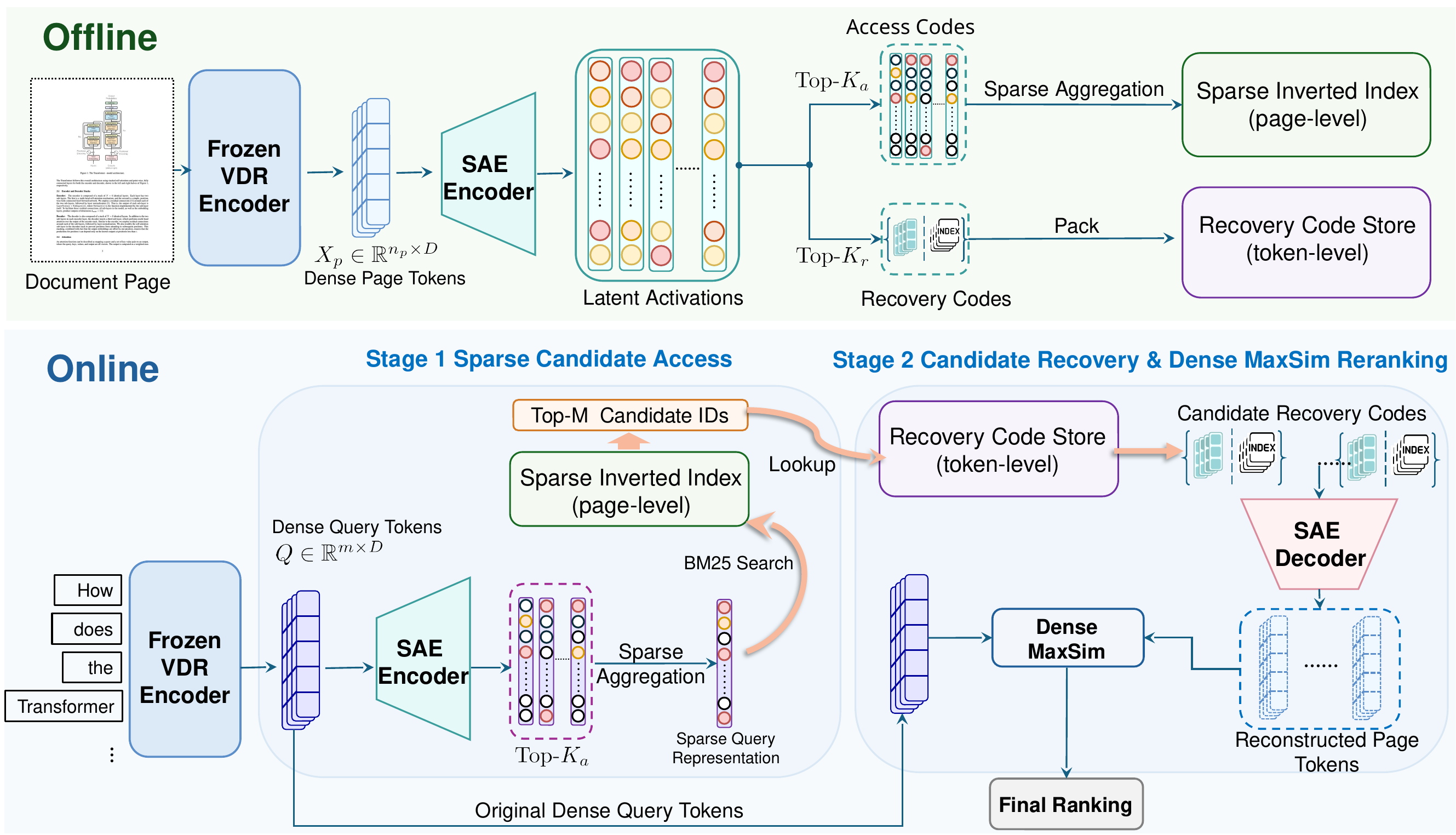}
	\caption{
		ReLI: Offline indexing and online retrieval.
		Ranked SAE activations produce access codes for a page-level sparse index and recovery codes for token reconstruction. Sparse retrieval selects candidates, whose page tokens are reconstructed for MaxSim reranking with the original dense query tokens.
	}
	\label{fig:reli_framework}
\end{figure*}

ReLI keeps the VDR encoder frozen and preserves its original dense query tokens and MaxSim scoring rule. From the same ranked SAE activations, it forms access codes for sparse candidate retrieval and recovery codes that replace stored dense page-token embeddings and support reconstruction. The access budget $K_a$ controls access-code sparsity, the recovery budget $K_r$ controls reconstruction fidelity and recovery-code storage, and the candidate budget $M$ bounds online reconstruction and Dense MaxSim. This keeps corpus-wide access sparse and restricts reconstruction and Dense MaxSim to shortlisted pages. Figure~\ref{fig:reli_framework} summarizes the resulting storage and retrieval flow.

\noindent\textbf{Dense late interaction.}
We follow the ColPali-style late-interaction formulation~\cite{faysse2025colpali}. Let $\mathcal{D}$ denote a corpus of document pages. For a query and a page $p\in\mathcal{D}$, the dense late-interaction score is:
\begin{equation}
	\operatorname{MaxSim}(Q,X_p)
	=
	\sum_{i=1}^{m}
	\max_{1\leq j\leq n_p}
	q_i^{\top}x_{p,j},
	\label{eq:dense_maxsim}
\end{equation}
where $Q=\{q_i\}_{i=1}^{m}$ and $X_p=\{x_{p,j}\}_{j=1}^{n_p}$ are the query- and page-token embeddings, respectively. All token embeddings are L2-normalized in $\mathbb{R}^{D}$, where $m$ and $n_p$ denote the corresponding token counts and $D$ is the embedding dimension. Each query token contributes its strongest page-token match. ReLI retains Eq.~\eqref{eq:dense_maxsim} for reranking and reconstructs page-token embeddings only for shortlisted pages.

\subsection{Reconstructive Late Interaction}

\noindent\textbf{Dual-budget sparse representation and storage.}
For each backbone, ReLI uses one Top-$K$ SAE~\cite{SAE,TopKSAE}. Let
$\operatorname{Enc}:\mathbb{R}^{D}\rightarrow\mathbb{R}^{L}$ and
$\operatorname{Dec}:\mathbb{R}^{L}\rightarrow\mathbb{R}^{D}$
denote its encoder and decoder, where $L$ is the dictionary size. For a page-token embedding $x_{p,j}$, the encoder produces:
\begin{equation}
	h_{p,j}
	=
	\operatorname{Enc}(x_{p,j}),
	\qquad
	z_{p,j}^{(K)}
	=
	\operatorname{TopK}_{K}(h_{p,j}),
	\label{eq:sae_code}
\end{equation}
where $h_{p,j}\in\mathbb{R}^{L}$ is the latent activation vector.
The operator $\operatorname{TopK}_{K}$ selects its $K$ largest
entries, retains their positive values, and sets all remaining
entries to zero. Thus, $z_{p,j}^{(K)}\in\mathbb{R}_{\geq 0}^{L}$
contains at most $K$ nonzero activations.

Applying Eq.~\eqref{eq:sae_code} with $K_a$ and $K_r$ produces two truncations of the same ranked activations. The access budget $K_a$ determines the code used for candidate retrieval, and the recovery budget $K_r$ determines the code stored for page-token reconstruction. Separating these budgets lets candidate access remain highly sparse once candidate coverage is sufficient. A larger recovery budget can then improve page-token fidelity without enlarging the page-level index. For each page, ReLI pools its access codes into a page-level sparse representation for inverted indexing. The recovery store retains the active coordinates and values of every token-level recovery code. Together, the page-level index and token-level recovery store support sparse corpus access and on-demand reconstruction without storing dense page-token embeddings.

\noindent\textbf{Sparse candidate access.}
ReLI aggregates token-level access codes into page-level sparse representations, enabling inverted-index retrieval before any page-token reconstruction. At query time, the same SAE encoder maps each query token to an access code:
\begin{equation}
	z_{Q,i}^{(K_a)}
	=
	\operatorname{TopK}_{K_a}
	\bigl(\operatorname{Enc}(q_i)\bigr).
	\label{eq:query_access_code}
\end{equation}
We aggregate the page and query codes with SPLADE-style log-sum pooling~\cite{splade}:
\begin{equation}
	\begin{aligned}
		a_p
		&=
		\sum_{j=1}^{n_p}
		\log\!\bigl(1+z_{p,j}^{(K_a)}\bigr),
		\\[-1pt]
		a_Q
		&=
		\sum_{i=1}^{m}
		\log\!\bigl(1+z_{Q,i}^{(K_a)}\bigr),
	\end{aligned}
	\label{eq:sparse_pooling}
\end{equation}
where the logarithm is applied elementwise and
$a_p,a_Q\in\mathbb{R}^{L}$ are the pooled page and query representations. Log-sum pooling accumulates repeated evidence for each latent feature across tokens and dampens individual large activations. This produces compact page-level representations suited to candidate access. BM25~\cite{bm25} scores the query representation against the indexed pages and returns the top-$M$ candidates:
\begin{equation}
	\mathcal{C}_Q
	=
	\operatorname{TopM}_{p\in\mathcal{D}}
	\operatorname{BM25}(a_Q,a_p),
	\label{eq:candidate_retrieval}
\end{equation}
where $\mathcal{C}_Q\subseteq\mathcal{D}$ is the candidate set. The access budget $K_a$ controls the sparsity of token contributions to the index, while $M$ determines the pages passed to reconstruction and Dense MaxSim. Index pruning and retrieval parameters are provided in Appendix~\ref{app:backbones_training_configuration}.

\noindent\textbf{Candidate recovery and Dense MaxSim reranking.}
After sparse access returns the candidate set $\mathcal{C}_Q$, ReLI reconstructs page-token embeddings only for these pages. For each $p\in\mathcal{C}_Q$, ReLI decodes the token-level recovery codes and normalizes the outputs:
\begin{equation}
	\widehat{x}_{p,j}^{(K_r)}
	=
	\operatorname{Dec}\!\left(z_{p,j}^{(K_r)}\right),
	\qquad
	\widetilde{x}_{p,j}^{(K_r)}
	=
	\frac{\widehat{x}_{p,j}^{(K_r)}}
	{\left\lVert\widehat{x}_{p,j}^{(K_r)}\right\rVert_2},
	\label{eq:candidate_reconstruction}
\end{equation}
where $\widehat{x}_{p,j}^{(K_r)}\in\mathbb{R}^{D}$ is the decoder output and $\widetilde{x}_{p,j}^{(K_r)}\in\mathbb{R}^{D}$ is its L2-normalized reconstruction. Let
$\widetilde{X}_{p}^{(K_r)}
=
\{\widetilde{x}_{p,j}^{(K_r)}\}_{j=1}^{n_p}$.
ReLI keeps the original dense query tokens $Q$ and applies Eq.~\eqref{eq:dense_maxsim} to $Q$ and $\widetilde{X}_{p}^{(K_r)}$ for candidate reranking. Restricting both reconstruction and Dense MaxSim to $\mathcal{C}_Q$ makes their online cost depend on the candidate budget $M$.

\subsection{Recovery-Oriented SAE Training}

Candidate reranking requires accurate page-token reconstruction across the sparse recovery budgets used at inference, with greater fidelity for tokens that contribute more to MaxSim. A standard Top-$K$ SAE~\cite{TopKSAE} applies uniform reconstruction at a single budget:
\begin{equation}
	\mathcal{L}_{\mathrm{rec}}^{(K)}
	=
	\frac{1}{|\mathcal{B}|}
	\sum_{(p,j)\in\mathcal{B}}
	\left\lVert
	x_{p,j}
	-
	\widehat{x}_{p,j}^{(K)}
	\right\rVert_2^2,
	\label{eq:standard_reconstruction}
\end{equation}
where $\mathcal{B}$ is a mini-batch of page-token embeddings and
$\widehat{x}_{p,j}^{(K)}
=
\operatorname{Dec}\!\left(z_{p,j}^{(K)}\right)$
is the reconstruction at budget $K$. This objective weights all page tokens equally and directly supervises only one sparsity level. Our recovery-oriented strategy combines evidence-guided token weighting with boundary-adaptive budget supervision.

\noindent\textbf{Evidence-Guided Reconstruction Loss.}
Under tight sparsity budgets, ReLI assigns greater reconstruction weight to page tokens that contribute more to dense query--page matching. For each positive query--page pair, winner evidence identifies page tokens selected by MaxSim. This signal is precise but sparse because each query token selects only one page token. Response evidence broadens supervision to additional tokens with strong query similarity. We combine and normalize these signals across positive queries to obtain a fixed token-evidence vector $\overline{e}_p$. Its exact construction is provided in Appendix~\ref{app:backbones_training_configuration}.

Let
$\ell_{p,j}^{(K)}
=
\lVert x_{p,j}-\widehat{x}_{p,j}^{(K)}\rVert_2^2$
denote the reconstruction error of token $(p,j)$. We define:
\begin{equation}
	\begin{aligned}
		w_{p,j}
		&=
		\min
		\left\{
		w_{\max},
		1+\beta\overline{e}_{p,j}
		\right\},
		\\
		\mathcal{L}_{\mathrm{EGR}}^{(K)}
		&=
		\frac{
			\sum_{(p,j)\in\mathcal{B}}
			w_{p,j}\ell_{p,j}^{(K)}
		}{
			\sum_{(p,j)\in\mathcal{B}}
			w_{p,j}
		},
	\end{aligned}
	\label{eq:egr_loss}
\end{equation}
where $\beta\geq0$ controls the evidence strength and
$w_{\max}\geq1$ caps the weight. Larger evidence scores increase a token's contribution to reconstruction. The same evidence also guides token sampling; implementation details are given in Appendix~\ref{app:backbones_training_configuration}.

\noindent\textbf{Boundary-Adaptive Supervision.}
ReLI supervises reconstruction across a progressively tightening
sparsity boundary and the recovery budgets used at inference.
Following prior $K$-annealing practice~\cite{csrv2},
at training step $t$, the current budget $K_t$ decreases linearly
from $K_{\mathrm{start}}$ to a backbone-specific endpoint $K_\star$
and then remains fixed. The companion budget
$K_c(t)=\min\{K_{\mathrm{start}},\operatorname{round}(\mu K_t)\}$
provides a higher-budget reconstruction target whenever
$K_c(t)>K_t$, where $\mu$ is a fixed multiplier.
A fixed set $\mathcal{K}_{\mathrm{fix}}$ directly supervises selected
recovery budgets. We combine these reconstruction terms as:
\begin{equation}
	\begin{aligned}
		\mathcal{L}_{\mathrm{rec}}(t)
		={}&
		\mathcal{L}_{\mathrm{rec}}^{(K_t)}
		+
		\lambda_c\delta_t
		\mathcal{L}_{\mathrm{rec}}^{(K_c(t))}
		\\
		&+
		\sum_{K\in\mathcal{K}_{\mathrm{fix}}}
		\omega_K
		\mathcal{L}_{\mathrm{rec}}^{(K)},
	\end{aligned}
	\label{eq:boundary_reconstruction}
\end{equation}
where
$\delta_t=\mathbf{1}\!\left[K_c(t)>K_t\right]$
activates the companion term only when its budget exceeds the current budget.

EGR is applied at the current and fixed recovery budgets.
The companion retains standard reconstruction. The complete training objective is:
\begin{equation}
	\begin{aligned}
		\mathcal{L}_{\mathrm{train}}(t)
		={}&
		\mathcal{L}_{\mathrm{rec}}(t)
		+
		\lambda_e^{\mathrm{cur}}
		\mathcal{L}_{\mathrm{EGR}}^{(K_t)}
		\\
		&+
		\lambda_e^{\mathrm{fix}}
		\sum_{K\in\mathcal{K}_{\mathrm{fix}}}
		\omega_K
		\mathcal{L}_{\mathrm{EGR}}^{(K)}
		+
		\lambda_{\mathrm{aux}}
		\mathcal{L}_{\mathrm{aux}}^{(K_t)},
	\end{aligned}
	\label{eq:training_objective}
\end{equation}
where $\lambda_e^{\mathrm{cur}}$, $\lambda_e^{\mathrm{fix}}$, and
$\lambda_{\mathrm{aux}}$ weight the corresponding EGR terms and
the TopKSAE dead-latent auxiliary loss~\cite{TopKSAE}. Exact schedules and coefficients are provided in Appendix~\ref{app:backbones_training_configuration}.

\section{Experiments}
\label{sec:experiments}

\begin{figure*}[t]
	\centering
	\includegraphics[width=\textwidth]{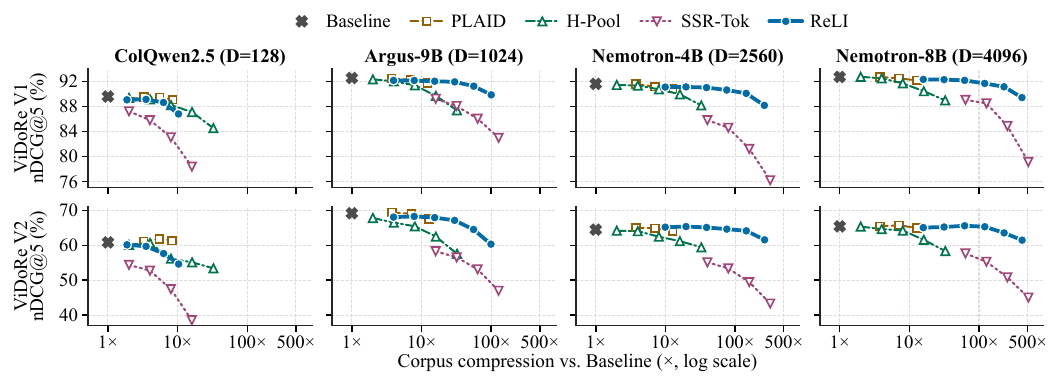}
	\caption{
		Quality--storage frontiers on ViDoRe V1 and V2.
		Compression is relative to the dense baseline and excludes fixed weights. Curves sweep PLAID bits $\{1,2,4\}$, H-Pool factors $p\in\{2,4,8,16,32\}$, SSR-Tok budgets $K\in\{4,8,16,32\}$, and ReLI recovery budgets $K_r\in\{4,8,16,32\}$ with $K_a=8$. Higher-dimensional backbones additionally use $K_r\in\{64,128\}$.
	}
	\label{fig:quality_storage_frontiers}
\end{figure*}

\begin{table*}[t]
	\centering
	\small
	\setlength{\tabcolsep}{3.0pt}
	\begin{tabularx}{\textwidth}{@{}l*{8}{Y}@{}}
		\toprule
		\multirow{2}{*}{\textbf{System}}
		& \multicolumn{4}{c}{\textbf{ViDoRe V1}}
		& \multicolumn{4}{c}{\textbf{ViDoRe V2}} \\
		\cmidrule(lr){2-5}
		\cmidrule(lr){6-9}
		& nDCG@5 $\uparrow$
		& MB $\downarrow$
		& Comp.\ ($\times$) $\uparrow$
		& ms/q $\downarrow$
		& nDCG@5 $\uparrow$
		& MB $\downarrow$
		& Comp.\ ($\times$) $\uparrow$
		& ms/q $\downarrow$ \\
		\midrule
		
		\multicolumn{9}{@{}l}{\textbf{ColQwen2.5} ($D=128$)} \\
		Baseline
		& 89.59 & 1{,}288.03 & 1.00 & 48.71
		& 60.81 & 875.53 & 1.00 & 79.81 \\
		PLAID (1-bit)
		& 89.09 & \textbf{151.91} & \textbf{8.48} & 11.16
		& \textbf{61.32} & \textbf{105.51} & \textbf{8.30} & 14.60 \\
		H-Pool ($p=4$)
		& \underline{89.14} & \underline{320.45} & \underline{4.02} & 39.00
		& \underline{60.66} & \underline{217.80} & \underline{4.02} & 63.89 \\
		SSR-Tok ($K=32$)
		& 87.22 & 651.61 & 1.98 & 22.54
		& 54.38 & 445.66 & 1.96 & 58.43 \\
		\rowcolor{gray!10}
		\textbf{ReLI} (Stored-Dense)
		& \textbf{89.57} & 1{,}341.04 & 0.96 & \underline{10.15}
		& 60.46 & 913.88 & 0.96 & \underline{10.72} \\
		\rowcolor{gray!10}
		\textbf{ReLI} ($K_r=16$)
		& 89.12 & 378.84 & 3.40 & \textbf{9.76}
		& 59.69 & 261.19 & 3.35 & \textbf{10.17} \\
		\midrule
		
		\multicolumn{9}{@{}l}{\textbf{Argus-9B} ($D=1024$)} \\
		Baseline
		& 92.54 & 16{,}947.45 & 1.00 & 217.85
		& 69.15 & 10{,}400.93 & 1.00 & 337.39 \\
		PLAID (1-bit)
		& 91.77 & 1{,}391.49 & 12.18 & 108.75
		& 67.55 & 811.01 & 12.82 & 129.64 \\
		H-Pool ($p=4$)
		& 92.01 & 4{,}227.33 & 4.01 & 81.32
		& 66.49 & 2{,}595.80 & 4.01 & 126.02 \\
		SSR-Tok ($K=32$)
		& 89.22 & \textbf{1{,}126.38} & \textbf{15.05} & 49.32
		& 58.29 & \textbf{717.23} & \textbf{14.50} & 101.36 \\
		\rowcolor{gray!10}
		\textbf{ReLI} (Stored-Dense)
		& \textbf{92.50} & 17{,}051.15 & 0.99 & \underline{35.07}
		& \textbf{68.81} & 10{,}491.60 & 0.99 & \underline{33.23} \\
		\rowcolor{gray!10}
		\textbf{ReLI} ($K_r=32$)
		& \underline{92.03} & \underline{1{,}196.46} & \underline{14.16} & \textbf{13.07}
		& \underline{67.91} & \underline{774.28} & \underline{13.43} & \textbf{12.84} \\
		\midrule
		
		\multicolumn{9}{@{}l}{\textbf{Nemotron-4B} ($D=2560$)} \\
		Baseline
		& 91.61 & 26{,}111.63 & 1.00 & 308.91
		& 64.46 & 17{,}600.56 & 1.00 & 516.77 \\
		PLAID (1-bit)
		& 90.84 & 2{,}046.63 & 12.76 & 174.16
		& 64.09 & 1{,}385.41 & 12.70 & 227.77 \\
		H-Pool ($p=4$)
		& \underline{91.33} & 6{,}513.32 & 4.01 & 108.65
		& 64.03 & 4{,}388.95 & 4.01 & 178.21 \\
		SSR-Tok ($K=32$)
		& 85.82 & \textbf{820.69} & \textbf{31.82} & \underline{44.68}
		& 55.14 & \textbf{607.90} & \textbf{28.95} & 124.27 \\
		\rowcolor{gray!10}
		\textbf{ReLI} (Stored-Dense)
		& \textbf{91.51} & 26{,}296.91 & 0.99 & 48.88
		& \underline{64.46} & 17{,}779.71 & 0.99 & \underline{50.56} \\
		\rowcolor{gray!10}
		\textbf{ReLI} ($K_r=32$)
		& 91.01 & \underline{922.01} & \underline{28.32} & \textbf{14.74}
		& \textbf{65.10} & \underline{703.10} & \underline{25.03} & \textbf{15.75} \\
		\midrule
		
		\multicolumn{9}{@{}l}{\textbf{Nemotron-8B} ($D=4096$)} \\
		Baseline
		& 92.71 & 41{,}777.44 & 1.00 & 461.58
		& 65.39 & 28{,}160.12 & 1.00 & 775.72 \\
		PLAID (1-bit)
		& 92.16 & 3{,}245.89 & 12.87 & 192.15
		& 64.93 & 2{,}196.33 & 12.82 & 231.07 \\
		H-Pool ($p=4$)
		& \underline{92.49} & 10{,}421.25 & 4.01 & 152.32
		& 64.62 & 7{,}022.27 & 4.01 & 254.54 \\
		SSR-Tok ($K=32$)
		& 89.05 & \textbf{921.36} & \textbf{45.34} & \underline{47.44}
		& 57.64 & \textbf{708.57} & \textbf{39.74} & 125.72 \\
		\rowcolor{gray!10}
		\textbf{ReLI} (Stored-Dense)
		& \textbf{92.69} & 42{,}065.21 & 0.99 & 70.91
		& \underline{65.39} & 28{,}441.24 & 0.99 & \underline{74.38} \\
		\rowcolor{gray!10}
		\textbf{ReLI} ($K_r=32$)
		& 92.17 & \underline{1{,}074.84} & \underline{38.87} & \textbf{20.23}
		& \textbf{65.58} & \underline{855.40} & \underline{32.92} & \textbf{21.49} \\
		
		\bottomrule
	\end{tabularx}
	
	\caption{
		Retrieval quality, complete serving footprint, compression, and latency at fixed operating points on ViDoRe V1/V2. Shaded rows denote ReLI. Within each backbone and suite, bold marks the best value and underlining marks the second best. Rankings exclude the baseline, which uses exhaustive MaxSim on uncompressed page-token embeddings.
	}
	\label{tab:main_comparison}
\end{table*}

\subsection{Experimental Setup}
\label{subsec:experimental_setup}

\noindent\textbf{Benchmarks and backbones.}\enspace
We evaluate ViDoRe V1 (10 datasets, 3,871 queries) and V2 (4 datasets, 1,152 queries)~\cite{ViDoReBenchmark} using four frozen late-interaction VDR backbones: ColQwen2.5 ($D=128$)~\cite{faysse2025colpali}, Argus-9B ($D=1024$)~\cite{argus}, Nemotron-4B ($D=2560$), and Nemotron-8B ($D=4096$)~\cite{nemotron}. For corpus scaling, we use Nemotron-4B on the MIRACL-VISION English subset (42,971 pages, 447 queries)~\cite{osmulski2025miracl}.

\noindent\textbf{Compared systems.}\enspace
On ViDoRe, we compare ReLI with the uncompressed baseline, PLAID~\cite{plaid}, hierarchical token pooling (H-Pool)~\cite{H-Pooling}, and exact full-corpus Sparse MaxSim (SSR-Tok)~\cite{SSR}. PLAID uses FastPlaid, and H-Pool uses the hierarchical pooling implementation from ColPali-engine. We adapt SSR-Tok to VDR using its reported hyperparameters and ReLI's training corpus. The Stored-Dense control applies MaxSim to the original dense embeddings of ReLI's sparse candidates. Within each backbone, all systems share the same precomputed query- and page-token embeddings. Table~\ref{tab:main_comparison} reports PLAID at 1 bit, the prior H-Pool setting $p=4$~\cite{H-Pooling}, and SSR-Tok at the reported $K=32$. ReLI uses $K_r=16$ for ColQwen2.5 and $K_r=32$ for the other backbones.

\noindent\textbf{Evaluation metrics.}\enspace
\emph{Retrieval quality.} We report nDCG@5 on a 0--100 scale, averaging queries within each ViDoRe dataset and datasets equally within each suite; MIRACL-VISION uses all evaluation queries. Each SAE-based result comes from a single training run. \emph{Storage.} We report storage in decimal MB/GB, excluding the shared frozen VLM; serving footprints include all method-specific artifacts, with ReLI and SSR-Tok codes counted in a common format on ViDoRe. Compression is baseline storage divided by method storage under the same scope, backbone, and suite. \emph{Latency.} We measure each system's native warm-serving latency at batch size one, from precomputed dense query-token embeddings to host-side Top-5 results, excluding index construction and one-time loading. Each repeat uses the same fixed subset of up to 100 queries per ViDoRe dataset, with equal dataset weighting. MIRACL-VISION repeats use the same fixed set of 100 queries. Across three repeats, we report the median latency in milliseconds per query (ms/q).

\noindent\textbf{Implementation details.}\enspace
For each backbone, we train a Top-$K$ SAE on page-token embeddings from approximately 49,000 pages across 16 sources, including the ColPali training set~\cite{faysse2025colpali}, English VDR~\cite{vdr_multilingual_train}, and synthetic and in-domain VisRAG data~\cite{yu2025visrag}. EGR weights use only training queries and qrels; evaluation queries and qrels are excluded from SAE training. All SAEs use $L=16{,}384$; the $K$-annealing schedule ends at $K_{\star}=8$ for ColQwen2.5 and 16 otherwise, with $\mathcal{K}_{\mathrm{fix}}=\{8,16,32\}$. Defaults are $K_a=8$, $M=100$, and $K_r=16$ for ColQwen2.5 or 32 otherwise. Unless noted otherwise, each training and retrieval run uses one NVIDIA A800 80GB GPU.

\begin{figure}[t]
	\centering
	\includegraphics[width=\columnwidth]{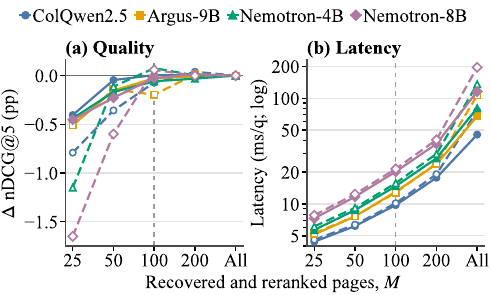}
	\caption{
		Candidate-budget trade-off.
		(a) nDCG@5 relative to all-page recovery and (b) total latency as the number of recovered and reranked pages $M$ varies. $\Delta$ denotes the score difference from all-page recovery. Filled solid lines indicate ViDoRe V1, and open dashed lines indicate V2.
	}
	\label{fig:candidate_budget}
\end{figure}

\begin{figure*}[t]
	\centering
	\includegraphics[width=\textwidth]{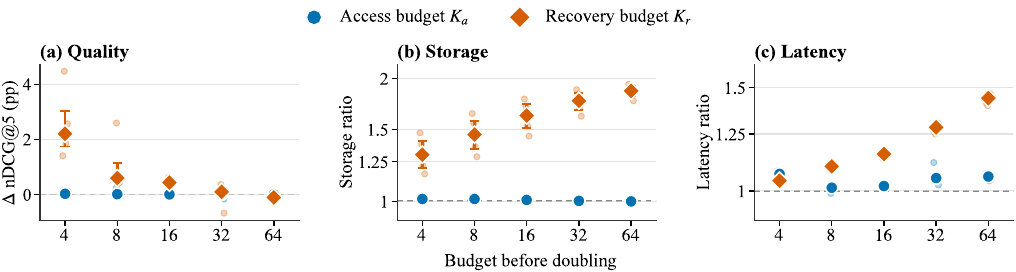}
	\caption{
		Marginal effects of access and recovery budgets for Argus-9B and Nemotron-4B.
		Doubling $K_a$ or $K_r$ changes
		(a) nDCG@5,
		(b) the complete serving footprint,
		and (c) latency.
		Pale points show matched-setting medians;
		large markers and whiskers show the median and IQR across backbone--suite pairs.
		Storage and latency are reported as after-to-before ratios.
	}
	\label{fig:ka_kr_marginal_effects}
\end{figure*}

\subsection{System Evaluation}
\label{subsec:main_results}

\noindent\textbf{Benchmark evaluation.}\enspace
In Figure~\ref{fig:quality_storage_frontiers}, ReLI is consistently more accurate than SSR-Tok at equal budgets, and the gap widens as the budget shrinks.
Even at half the budget ($K_r=K/2$), ReLI scores higher while storing less, dominating every SSR-Tok point with $K\ge 8$.
Along ReLI's curves, quality flattens near the default $K_r$: doubling it changes V1 nDCG@5 by $-0.06$ to $+0.12$ points across backbones but adds $88\%$--$97\%$ storage.

Table~\ref{tab:main_comparison} reports the fixed operating points on V1 and V2. The Stored-Dense control isolates sparse candidate retrieval and stays within $0.35$ nDCG@5 points of the baseline while yielding $4.80\times$--$10.43\times$ speedups. Its $0.96\times$--$0.99\times$ compression leaves storage effectively uncompressed. Together with the fixed-code comparison in Figure~\ref{fig:sp_roles}, this result shows that sparse codes remain effective for candidate retrieval while decoding improves final matching. On ViDoRe-scale corpora, the small Stored-Dense gap indicates that the remaining quality loss comes mainly from reconstruction rather than candidate access. ReLI stays within $1.24$ points of the baseline across all eight backbone--suite pairs, with $3.35\times$--$38.87\times$ compression and $4.99\times$--$36.10\times$ speedups. Avoiding stored dense candidate tokens also makes ReLI $2.59\times$--$3.51\times$ faster than the Stored-Dense control on higher-dimensional backbones. ReLI is faster than 1-bit PLAID in all eight pairs; under fixed sparse budgets and candidate budget $M$, both compression and speedup increase with $D$. Only ColQwen2.5 V2 favors PLAID in quality--storage. For both Nemotron backbones on V2, ReLI is on par with the baseline ($+0.64$ and $+0.19$ points).

\begin{table}[t]
	\centering
	\small
	\setlength{\tabcolsep}{0.75pt}
	\begin{tabular*}{\columnwidth}{@{\extracolsep{\fill}}lcrrr@{}}
		\toprule
		\textbf{System}
		& \textbf{$M$}
		& \textbf{nDCG@5 $\uparrow$}
		& \textbf{Storage (GB) $\downarrow$}
		& \textbf{ms/q $\downarrow$}
		\\
		\midrule
		Baseline
		& -- & 66.92 & 175.57 & 112{,}891.87 \\
		PLAID (1-bit)
		& -- & 66.05 & 11.69 & 308.88 \\
		H-Pool ($p=4$)
		& -- & 65.89 & 43.78 & 6{,}885.34 \\
		SSR-Tok ($K=32$)
		& -- & 56.71 & 10.98$^\dagger$ & 10{,}543.46 \\
		\midrule
		ReLI
		& 100 & 62.45 & \textbf{4.78} & \textbf{31.61} \\
		ReLI
		& 500 & 64.48 & \textbf{4.78} & 116.15 \\
		ReLI
		& 1{,}000 & 66.17 & \textbf{4.78} & 179.74 \\
		\rowcolor{gray!10}
		\textbf{ReLI}
		& \textbf{1{,}500} & \textbf{66.68} & \textbf{4.78} & 243.71 \\
		ReLI
		& All & 66.54 & \textbf{4.78} & 5{,}358.93 \\
		\bottomrule
	\end{tabular*}
	\caption{
		Nemotron-4B on the full English subset of MIRACL-VISION across candidate budgets $M$. $^\dagger$Recorded with our adapted SSR-Tok serialization; see Appendix~\ref{app:corpus_size_scaling}.
	}
	\label{tab:miracl_full_corpus}
\end{table}

\noindent\textbf{Large-corpus evaluation.}\enspace
On the full corpus (Table~\ref{tab:miracl_full_corpus}), ReLI at $M=1{,}000$ matches 1-bit PLAID in nDCG@5 while running $1.72\times$ faster with 59.1\% less storage; at $M=1{,}500$, it is 0.63 points higher and still faster.
It also comes within 0.24 points of the exhaustive baseline, whose 175.57\,GB index exceeds the 120\,GB host memory and thus inflates its latency.
Quality rises by 4.23 points from $M=100$ to its peak at $M=1{,}500$, while all-page reranking is 0.14 points lower and $21.99\times$ slower. Small $M$ limits candidate coverage; beyond saturation, extra reconstruction adds cost without improving the top ranks. Storage remains 4.78 GB across $M$, allowing this trade-off to change without rebuilding the index. From 1,000 to 42,971 pages, latency at a fixed $M=100$ rises $2.13\times$; keeping ReLI within 0.5 points of the baseline requires $M$ to grow from 100 to 1,500, raising latency $17\times$ for a $43\times$ larger corpus (Table~\ref{tab:supp_miracl_quality_target}).

\subsection{Efficiency Analysis and Ablations}
\label{subsec:analysis}

\noindent\textbf{Candidate-budget trade-off.}\enspace
Figure~\ref{fig:candidate_budget} isolates $M$ with fixed access and recovery representations. At $M=25$, mean nDCG@5 trails all-page recovery by 0.45 points on V1 and 1.03 points on V2, making V2 more sensitive to a small candidate set. Both gaps narrow to 0.03 points at $M=100$. Increasing $M$ from 100 to 200 yields no significant nDCG@5 gain in any of the eight backbone--suite pairs but raises latency by 83\% and 88\% on V1 and V2. All-page recovery adds only 0.03 points over $M=100$ while increasing latency by $5.35\times$ and $8.55\times$. On both suites, $M=100$ is near quality saturation without corpus-wide decoding and reranking. 

\noindent\textbf{Access and recovery budget allocation.}\enspace
Figure~\ref{fig:ka_kr_marginal_effects} shows sharply different marginal effects. Across transitions, the median effects of doubling $K_a$ are at most 0.03 nDCG@5 points, 1.4\% in storage, and 6.9\% in latency. Doubling $K_r$ from 4 to 8 gains 2.20 points, but the gain falls to 0.10 points from 32 to 64 and $-0.11$ points from 64 to 128. Across these transitions, the storage ratio rises from 1.30 to 1.86 and the latency ratio from 1.04 to 1.44. For this cohort, $K_r=32$ lies near the quality--cost knee, while $K_a$ can remain small once candidate retrieval is adequate.

\begin{table}[t]
	\centering
	\small
	\setlength{\tabcolsep}{1.5pt}
	\begin{tabular}{@{}lcccccccc@{}}
		\toprule
		\multirow{2}{*}{Training}
		& \multicolumn{2}{c}{\makecell{ColQwen\\2.5}}
		& \multicolumn{2}{c}{\makecell{Argus\\9B}}
		& \multicolumn{2}{c}{\makecell{Nemotron\\4B}}
		& \multicolumn{2}{c}{\makecell{Nemotron\\8B}} \\
		\cmidrule(lr){2-3}
		\cmidrule(lr){4-5}
		\cmidrule(lr){6-7}
		\cmidrule(lr){8-9}
		& V1 & V2
		& V1 & V2
		& V1 & V2
		& V1 & V2 \\
		\midrule
		
		Standard
		& 88.35 & 57.97
		& 90.73 & 65.39
		& 89.88 & 63.70
		& 90.05 & 60.96 \\
		
		BA
		& 88.68 & 58.55
		& 91.25 & 66.22
		& 90.31 & 64.18
		& 90.80 & 62.35 \\
		
		BA + Uniform
		& 88.72 & 58.51
		& 91.33 & 66.31
		& 90.37 & 64.13
		& 90.91 & 62.28 \\
		
		\rowcolor{gray!8}
		\textbf{BA + EGR}
		& \textbf{89.12} & \textbf{59.69}
		& \textbf{92.03} & \textbf{67.91}
		& \textbf{91.01} & \textbf{65.10}
		& \textbf{92.17} & \textbf{65.58} \\
		
		\bottomrule
	\end{tabular}
	\caption{
		SAE training ablations on ViDoRe V1/V2.
		Standard uses fixed-$K$ reconstruction;
		BA adds boundary-adaptive supervision;
		Uniform adds matched reconstruction terms with uniform token weighting and sampling;
		and EGR instead weights and samples tokens by MaxSim evidence.
		\mbox{Figure~\ref{fig:sp_roles}(b)} uses BA + EGR.
	}
	\label{tab:boundary_egr_ablation}
	
\end{table}

\noindent\textbf{Training ablation.}\enspace
Table~\ref{tab:boundary_egr_ablation} evaluates boundary-adaptive supervision and EGR. BA improves all eight backbone--suite pairs by $0.33$--$0.75$ nDCG@5 points on V1 and $0.48$--$1.39$ points on V2. The matched uniform control changes BA by at most 0.11 points with mixed signs, so extra reconstruction terms alone do not help consistently. BA + EGR improves every pair over this control by $0.40$--$1.26$ points on V1 and $0.97$--$3.30$ points on V2. Relative to Standard, its gains reach $0.77$--$2.12$ points on V1 and $1.40$--$4.62$ points on V2. V2 gains are larger for every backbone and peak at 4.62 points on Nemotron-8B.

\section{Conclusion}

We introduced ReLI, a plug-and-play framework for frozen multi-vector VDR backbones, based on the finding that sparse SAE codes suffice for candidate retrieval, while decoding them improves final ranking. ReLI retrieves candidates through a page-level sparse index and reranks their reconstructed page tokens against the original query with MaxSim. Its recovery-oriented SAE training combines boundary-adaptive supervision with EGR-Loss to improve reconstruction under tight sparsity budgets. Across backbones, benchmarks, and corpus scales, ReLI retains near-baseline retrieval quality while reducing storage and retrieval latency, with savings that grow with embedding dimension.

\section*{Acknowledgments}
This work is supported by the New Generation Artificial Intelligence-National Science and Technology Major Project (2026ZD0126602) and the National Natural Science Foundation of China (62576031, 62576301).

\bibliography{aaai2027}

\clearpage
\section*{Technical Appendices}
\appendix
\setcounter{figure}{0}
\setcounter{table}{0}
\setcounter{equation}{0}
\renewcommand{\thefigure}{S\arabic{figure}}
\renewcommand{\thetable}{S\arabic{table}}
\renewcommand{\theequation}{S\arabic{equation}}
\section{Reproducibility Details}
\label{app:reproducibility}

\subsection{Datasets and Training Data}
\label{app:datasets_training_data}

We evaluate on the ten-dataset ViDoRe V1 suite with 3,871 queries and the
four-dataset V2 suite with 1,152 queries~\cite{faysse2025colpali,ViDoReBenchmark}.
ReLI recovery budgets selected on V1 and the prespecified baseline settings are
applied unchanged to V2.
For large-corpus retrieval, we use the English subset of MIRACL-VISION, which
contains 42,971 pages and 447 evaluation queries~\cite{osmulski2025miracl}.
Table~\ref{tab:appendix_evaluation_benchmarks} lists the included datasets and
query counts.

The sparse autoencoder (SAE) training corpus combines four public repositories
from three source families: the ColPali training
set~\cite{faysse2025colpali}, the in-domain and synthetic training sets
released with VisRAG~\cite{yu2025visrag}, and the English configuration of VDR
Multilingual~\cite{vdr_multilingual_train}.
The source releases specify their training--evaluation partitions. ColPali
reports an explicit document-level check: ``no multi-page PDF document is used
both [in] ViDoRe and in the train set''~\cite{faysse2025colpali}. VisRAG follows the
original datasets' train--test splits and defines its in-domain setting using
VQA training data together with synthetic data~\cite{yu2025visrag}. Dataset
names shared with Table~\ref{tab:appendix_evaluation_benchmarks} identify the
corresponding training partitions of the source datasets. We load both VisRAG
repositories and the English VDR Multilingual configuration from their
released \texttt{train} splits.
Table~\ref{tab:appendix_training_data} reports the 16 sampling components and
their target page quotas. These upper bounds total 55,000 pages. The sampled
corpus contains approximately 49,000 pages.

Within each component, we shuffle query--page pairs with seed 42 and deduplicate
pages by image-content hash. The hash combines a $128\times128$ RGB resize, a
$64\times64$ center crop, the original image size, and the grayscale mean and
standard deviation. We retain up to the component quota and collect queries
associated with the retained pages. Once the page quota is reached, we
continue collecting queries linked to retained pages, up to a query limit equal
to three times the page quota. The frozen visual document retrieval (VDR)
backbone then produces the page-token embeddings used to train the SAE.

Boundary-adaptive supervision uses only page-token embeddings, so BA in Table~\ref{tab:boundary_egr_ablation} requires no relevance judgments.
Evidence-Guided Reconstruction (EGR) weights are computed from the sampled
training queries and their relevance judgments. ViDoRe V1, ViDoRe V2, and
MIRACL-VISION queries and relevance judgments are reserved for evaluation.

Re-running this sampling procedure yields 49,007 training pages. None is an
exact duplicate of a ViDoRe V2 or English MIRACL-VISION page. In ViDoRe V1,
75 of the 6,718 pages duplicate training pages from the ColPali training set:
74 of the 271 TAT-DQA pages and one DocVQA page. Excluding the 454 V1 queries
with a relevant page among them, with datasets still weighted equally, changes
ReLI's V1 nDCG@5 by $+0.04$, $+0.06$, and $+0.01$ points for ColQwen2.5,
Argus-9B, and Nemotron-4B, respectively. Per-query scores for the Nemotron-8B
run in Table~\ref{tab:main_comparison} were not retained.
This check measures exact page overlap, and we have yet to evaluate EGR on
domains held out from SAE training.

\begin{table}[t]
	\centering
	\small
	\setlength{\tabcolsep}{3.0pt}
	\begin{tabularx}{\columnwidth}{@{}l>{\raggedright\arraybackslash}Xr@{}}
		\toprule
		Benchmark & Included datasets & Queries \\
		\midrule
		ViDoRe V1
		& ArXivQA, DocVQA, InfoVQA, TabFQuAD, TAT-DQA, Shift Project,
		and SyntheticDocQA--AI, --Energy, --Government Reports, and
		--Healthcare
		& 3,871 \\
		ViDoRe V2
		& Biomedical Lectures, Economics Reports, ESG Reports, and
		Human-Labeled ESG Reports
		& 1,152 \\
		MIRACL-VISION
		& English subset (42,971 pages)
		& 447 \\
		\bottomrule
	\end{tabularx}
	\caption{Evaluation Benchmarks Used in This Study}
	\label{tab:appendix_evaluation_benchmarks}
\end{table}

\begin{table}[tb]
	\centering
	\small
	\setlength{\tabcolsep}{3.0pt}
	\begin{tabularx}{\columnwidth}{@{}l>{\raggedright\arraybackslash}Xr@{}}
		\toprule
		Source & Sampling components and target pages & Total \\
		\midrule
		ColPali
		& PDF (8,000), DocVQA (6,000), TAT-DQA (5,000),
		InfographicVQA (5,000), and ArXivQA (5,000)
		& 29,000 \\
		VisRAG in-domain
		& PlotQA (3,000), ArxivQA (1,000), InfoVQA (1,000),
		MP-DocVQA (1,000), SlideVQA (4,000), and ChartQA (2,000)
		& 12,000 \\
		VisRAG synthetic
		& NeurIPS papers (1,000), ManualsLib (5,000),
		Textbooks (4,000), and ICML papers (1,000)
		& 11,000 \\
		VDR Multilingual
		& English configuration (3,000)
		& 3,000 \\
		\midrule
		Total
		& 16 sampling components
		& 55,000 \\
		\bottomrule
	\end{tabularx}
	\caption{SAE Training Sources and Target Page Quotas}
	\label{tab:appendix_training_data}
\end{table}

\subsection{Backbones and Training Configuration}
\label{app:backbones_training_configuration}

\noindent\textbf{Backbone selection.}\enspace
We evaluate four public late-interaction backbones listed on the ViDoRe
leaderboard\footnote{\url{https://huggingface.co/spaces/vidore/vidore-leaderboard}},
spanning output dimensions from 128 to 4,096.
ColQwen2.5 is the official ColPali checkpoint based on
Qwen2.5-VL-3B~\cite{faysse2025colpali}. Argus-9B is based on
Qwen3.5-VL-9B-Instruct and uses the public BF16 checkpoint~\cite{argus}.
Nemotron-4B and Nemotron-8B use
Qwen3-VL-4B-Instruct and Qwen3-VL-8B-Instruct, respectively, within the
Nemotron ColEmbed V2 family~\cite{nemotron}. All checkpoints are loaded in
BF16 and remain frozen throughout SAE training and retrieval.
Table~\ref{tab:appendix_backbones} gives their exact public identifiers and
output dimensions.

\begin{table}[t]
	\centering
	\small
	\setlength{\tabcolsep}{3.0pt}
	\begin{tabularx}{\columnwidth}{@{}l>{\raggedright\arraybackslash}Xr@{}}
		\toprule
		Backbone & Hugging Face checkpoint & $D$ \\
		\midrule
		ColQwen2.5
		& \url{vidore/colqwen2.5-v0.2}
		& 128 \\
		Argus-9B
		& \url{DataScience-UIBK/Argus-Colqwen3.5-9b-v0-bf16}
		& 1,024 \\
		Nemotron-4B
		& \url{nvidia/nemotron-colembed-vl-4b-v2}
		& 2,560 \\
		Nemotron-8B
		& \url{nvidia/nemotron-colembed-vl-8b-v2}
		& 4,096 \\
		\bottomrule
	\end{tabularx}
	\caption{Frozen VDR Backbones}
	\label{tab:appendix_backbones}
\end{table}

\noindent\textbf{Shared SAE optimization.}\enspace
We train one Top-$K$ SAE per frozen backbone with latent width
$L=16{,}384$. Each SAE is trained for five epochs with batches of 4,096
page-token embeddings and seed 42. We use AdamW with learning rate
$3\times10^{-4}$, $(\beta_1,\beta_2)=(0.9,0.999)$, zero weight decay, and
gradient-norm clipping at 1. The learning rate increases linearly during a
1,000-step warmup and then follows cosine decay. Decoder columns are
renormalized after each optimizer step.

\noindent\textbf{Boundary adaptation and EGR.}\enspace
The active budget $K_t$ decreases linearly from
$K_{\mathrm{start}}$ to $K_\star$ over the first 70\% of training and
then remains at $K_\star$. The schedule endpoints are listed in
Table~\ref{tab:appendix_sae_configuration}. We use $\mu=4$, giving
the companion budget
$K_c(t)=\min\{K_{\mathrm{start}},\operatorname{round}(\mu K_t)\}$.
Its reconstruction receives weight $0.125$ whenever $K_c(t)>K_t$. The dead-latent
auxiliary term has coefficient $0.03125$ and a 4,000-step inactivity threshold.
The EGR coefficients are $0.025$ at $K_t$ and $0.05$ across the fixed recovery
budgets. The standard reconstruction and EGR terms at these budgets use weights
$(1,0.75,0.35)$, in the budget order shown in
Table~\ref{tab:appendix_sae_configuration}.

\noindent\textbf{Evidence construction.}\enspace
For each logical training source, we shuffle the positive query--page pairs
with seed 42 and retain at most 500 pairs. Before evidence scoring, we apply
$\nu(v)=v/\max\{\lVert v\rVert_2,10^{-12}\}$ to every query and page token.
For one retained pair, let
$s_{ij}=\nu(q_i)^\top\nu(x_{p,j})$ and let $n_p$ be the number of page tokens.
Winner evidence assigns
\begin{equation}
	e^{\mathrm{win}}_{p,j}
	=
	\max\!\left(
		\left\{
			s_{ij}:
			j=\arg\max_k s_{ik},\ s_{ij}>0
		\right\}
		\cup\{0\}
	\right).
	\label{eq:appendix_winner_evidence}
\end{equation}
For response evidence, define $r_j=\max_i s_{ij}$ and
\begin{equation}
	m_p
	=
	\min\!\left\{
		n_p,\,
		\max\!\left\{64,\operatorname{round}(0.02n_p)\right\}
	\right\}.
	\label{eq:appendix_response_count}
\end{equation}
Let $\mathcal{A}_p^+$ contain the positive-score tokens among the $m_p$ largest
values of $r_j$. With temperature $\tau=0.05$, response evidence is
\begin{equation}
	e^{\mathrm{resp}}_{p,j}
	=
	\begin{cases}
		\dfrac{\exp(r_j/\tau)}
		{\sum_{k\in\mathcal{A}_p^+}\exp(r_k/\tau)},
		& j\in\mathcal{A}_p^+,\\[5pt]
		0, & \text{otherwise}.
	\end{cases}
	\label{eq:appendix_response_evidence}
\end{equation}
Both evidence types have coefficient one. Repeated winner hits and overlap
between the two types are reduced by their elementwise maximum:
\begin{equation}
	\begin{aligned}
		h_{p,j}^{(q,p)}
		&=
		\max\!\left\{
			e^{\mathrm{win}}_{p,j},
			e^{\mathrm{resp}}_{p,j}
		\right\},\\
		\widetilde e_{p,j}^{(q,p)}
		&=
		\frac{h_{p,j}^{(q,p)}}
		{\max\{\sum_k h_{p,k}^{(q,p)},10^{-6}\}}.
	\end{aligned}
	\label{eq:appendix_pair_evidence}
\end{equation}
Pairs with zero total evidence are omitted. For the retained pair set
$\mathcal{P}$, we aggregate
$a_{p,j}=\sum_{q:(q,p)\in\mathcal{P}}\widetilde e_{p,j}^{(q,p)}$.
Normalization is performed separately within each page-embedding shard
$\mathcal{S}$. Let
$\mathcal{I}_{\mathcal{S}}^+
=\{(p,j)\in\mathcal{S}:a_{p,j}>0\}$. Specifically,
\begin{equation}
	\mu_{\mathcal{S}}
	=
	\begin{cases}
		\dfrac{
			\sum_{(p,j)\in\mathcal{I}_{\mathcal{S}}^+}a_{p,j}
		}{
			|\mathcal{I}_{\mathcal{S}}^+|
		},
		& |\mathcal{I}_{\mathcal{S}}^+|>0,\\[5pt]
			0, & \text{otherwise},
		\end{cases}
	\label{eq:appendix_shard_mean}
\end{equation}
\begin{equation}
	\overline e_{p,j}
	=
	\begin{cases}
		\dfrac{a_{p,j}}{\max\{\mu_{\mathcal{S}},10^{-6}\}},
		& \mu_{\mathcal{S}}>0,\\[5pt]
			0, & \text{otherwise},
		\end{cases}
	\label{eq:appendix_shard_evidence}
\end{equation}
and the training weight is
$w_{p,j}=\operatorname{clip}(1+2\overline e_{p,j},1,8)$.
A shard with no positive aggregate evidence receives unit weights.
The resulting weights are serialized in FP16 and cast to FP32 by the training
sampler.

\noindent\textbf{Evidence-aware sampling.}\enspace
During SAE training, a token is evidence-bearing when $w_{p,j}>1$. For a
training shard with $N$ tokens, of which $N_+$ are evidence-bearing, the sampler
uses
\begin{equation}
	N_+^\star
	=
	\begin{cases}
		0, & N_+=0,\\
		\min\!\left\{
			N,\,
			\max\!\left\{N_+,\operatorname{round}(0.1N)\right\}
		\right\},
		& N_+>0.
	\end{cases}
	\label{eq:appendix_evidence_sampling}
\end{equation}
If $0<N_+<N_+^\star$, evidence-bearing tokens are resampled with replacement;
the remaining positions use tokens with weight at most one. Thus the sampler
raises the evidence-bearing count to at least
$\operatorname{round}(0.1N)$ without reducing an existing higher count.
All $\operatorname{round}$ operations in this construction use Python's
round-to-nearest, ties-to-even convention.

\begin{table}[t]
	\centering
	\small
	\setlength{\tabcolsep}{2.5pt}
	\begin{tabularx}{\columnwidth}{@{}>{\raggedright\arraybackslash}Xcccc@{}}
		\toprule
		Backbone
		& $K_t$ schedule
		& $\mathcal{K}_{\mathrm{fix}}$
		& Warmup
		& $K_r$ \\
		\midrule
		ColQwen2.5
		& $32\rightarrow8$
		& $\{8,16,32\}$
		& 1,000
		& 16 \\
		Argus-9B
		& $64\rightarrow16$
		& $\{8,16,32\}$
		& 1,000
		& 32 \\
		Nemotron-4B
		& $128\rightarrow16$
		& $\{8,16,32\}$
		& 1,000
		& 32 \\
		Nemotron-8B
		& $128\rightarrow16$
		& $\{8,16,32\}$
		& 1,000
		& 32 \\
		\bottomrule
	\end{tabularx}
	\caption{SAE and Retrieval Settings by Backbone}
	\label{tab:appendix_sae_configuration}
\end{table}

\noindent\textbf{Retrieval configuration.}\enspace
Unless an experiment varies a budget explicitly, ReLI uses $K_a=8$, $M=100$,
and the recovery budgets reported in
Table~\ref{tab:appendix_sae_configuration}. For both pages and queries, the
activation $a_{i,f}$ of latent feature $f$ at token $i$ is pooled across tokens
as $w_f=\sum_i\log(1+a_{i,f})$. The page index retains up to 1,500 features
with the largest $w_f$, while each query retains up to 70 features with the
largest $w_f\operatorname{IDF}_f$. Candidates are ranked by BM25
($k_1=1.5$, $b=0.75$) over a compressed sparse row (CSR) index.
BM25 in Eq.~\eqref{eq:candidate_retrieval} scores page $p$ for query $Q$ as
\[
	\begin{aligned}
	s(Q,p) &= \sum_{f\in F_Q} w_{Q,f}\,\mathrm{IDF}_f\,
	\frac{(k_1+1)\,w_{p,f}}{w_{p,f}+k_1\bigl(1-b+b\,\ell_p/\bar{\ell}\bigr)},\\
	\mathrm{IDF}_f &= \log\!\Bigl(\frac{N-n_f+0.5}{n_f+0.5}+1\Bigr),
	\end{aligned}
\]
where $F_Q$ is the set of retained query features, and $w_{Q,f}$ and $w_{p,f}$
are the retained feature weights from $a_Q$ and $a_p$, respectively. The page
length $\ell_p=\sum_f w_{p,f}$ sums the retained page weights, and $\bar{\ell}$
is the mean page length over the corpus. Of the $N$ indexed pages, $n_f$
retain feature $f$.
No additional IDF threshold, document-frequency cutoff, or posting-list
budget is applied.
Recovery-code indices are stored as 16-bit integers and their values as FP16.
The original experiments use one NVIDIA A800 80GB GPU per run, and the
additional GPU runs documented here use one NVIDIA RTX PRO 6000 (96\,GB) GPU each.

\noindent\textbf{Offline costs and corpus updates.}\enspace
Table~\ref{tab:supp_offline_costs} reports offline costs for Nemotron-4B,
measured in a later run on one NVIDIA RTX PRO 6000 (96\,GB) GPU.
Timing starts from precomputed backbone embeddings. SAE training is a
one-time cost per backbone. On disk, the SAE query encoder and decoder
together occupy 251.74\,MB, including 83.89\,MB for the decoder. The ViDoRe
V1 access index occupies 17.42\,MB.
When pages are added or changed, we encode only the affected pages with the
frozen backbone and trained SAE. We store their new recovery codes, retain
the codes for unchanged pages, and rebuild the full access index from stored
page features because IDF depends on the whole corpus. For these 11,262
pages, the full indexing time in Table~\ref{tab:supp_offline_costs} gives an
upper bound on access-index construction alone.

\begin{table}[t]
	\centering
	\small
	\begin{tabular}{@{}lrl@{}}
		\toprule
		Step & Time & Scale \\
		\midrule
		EGR evidence & 2.3 min & 8,000 query--page pairs \\
		SAE training & 3.9 h & 5 epochs, 36.0M page tokens \\
		Encoding and indexing & 4.0 min & 11,262 ViDoRe pages \\
		\bottomrule
	\end{tabular}
	\caption{Offline costs for Nemotron-4B on one RTX PRO 6000 GPU, excluding
	backbone embedding extraction. Indexing includes SAE encoding, recovery-code
	storage, and access-index construction.}
	\label{tab:supp_offline_costs}
\end{table}

\subsection{Baseline Configuration and Selection}
\label{app:baseline_configuration}

\noindent\textbf{Uncompressed baseline.}\enspace
The baseline serializes the original page-token embeddings in FP16 and applies
exhaustive full-corpus MaxSim using the corresponding original dense query
tokens. All efficient systems for a given backbone start from the same
precomputed query- and page-token embeddings.

\noindent\textbf{PLAID.}\enspace
	We use the pinned FastPlaid 1.4.7.2110 implementation of
	PLAID~\cite{plaid}. Index construction uses seed 42, four k-means iterations,
	and at most 256 training points per centroid. For the formal 1-bit run, search
	returns 100 results with eight inverted-file (IVF) probes and 4,096 full
	scores, with low-memory mode disabled.

\noindent\textbf{H-Pool.}\enspace
We use the hierarchical token-pooling operator from ColPali-engine
0.3.13~\cite{H-Pooling}. Pooled page-token vectors are L2-normalized,
serialized in FP16, and scored with exhaustive MaxSim.

\noindent\mbox{\textbf{Additional token-reduction methods.}}\enspace
Light-ColPali/ColQwen2 derives token-merging configurations from a study of
pruning and merging; DocPruner applies adaptive patch-level pruning; and
Prune-then-Merge combines adaptive pruning with hierarchical
merging~\cite{light_colpali,docpruner,prune_then_merge}. Without official code,
we re-implemented them for Nemotron-4B and compare them with ReLI from the same
retrained setup in Figure~\ref{fig:supp_quality_storage}. DocPruner's original
adaptive attention threshold keeps nearly all tokens on this backbone, so we
apply its attention ranking at fixed keep ratios. Prune-then-Merge retains 50\%
of the tokens and then merges them with factor $m$. Across both suites, these
settings use 2.8--14.2 times ReLI's storage. All six score lower than ReLI on
V2. On V1, Light-ColPali at 25\% scores 0.14 points higher, and the other
settings score lower.

\noindent\textbf{SSR-Tok.}\enspace
We adapt the SSR-Tok training procedure~\cite{SSR} to each frozen VDR
backbone using the same training corpus as ReLI. The SAE uses latent width
16,384, auxiliary budget 2,048, five epochs, and seed 42. Training uses all document tokens, in-batch
negatives, and a 1,000-step warmup, with MaxSim and sparse contrastive loss weights of
0.05 and 0.1. L2-normalized query and page codes are scored directly by an
exact full-corpus sparse MaxSim index.

\noindent\textbf{Stored-Dense control.}\enspace
This diagnostic control reuses the candidate IDs returned by ReLI's sparse
access stage at budget $M=100$, gathers their page tokens from the canonical
	FP16 dense store, and applies MaxSim with the original dense query tokens. It
	excludes recovery codes and decoder parameters. Its serving footprint contains
	the dense page-token store, ReLI access index, and sparse query encoder.

	\noindent\textbf{Latency boundary.}\enspace
	We measure each system along its native warm-serving path, from precomputed
	dense query-token embeddings to host-side Top-5 results. Query-time data access
	and host--device transfers along this path are included. One-time index
	construction, artifact loading, and initialization occur before timing.
	In the full-corpus runs of Table~\ref{tab:miracl_full_corpus}, 1-bit PLAID keeps its
	index in GPU memory and ReLI keeps its access index in host RAM. The baseline
	and H-Pool page vectors, SSR-Tok postings, and ReLI recovery codes are
	memory-mapped files on the host; baseline and H-Pool vectors and ReLI's
	shortlisted codes are transferred to the GPU for scoring and decoding.
	The baseline's latency reflects this storage tier. Its effective scan rate, the
	dense store size divided by latency, is 8.65--8.78\,GB/s on MIRACL-VISION subsets
	of up to 20,000 pages, whose stores fit in the 120\,GB host memory, and drops to
	1.56\,GB/s on the full corpus, whose dense store occupies 175.57\,GB.

\begin{table}[tb]
	\centering
	\small
	\setlength{\tabcolsep}{3.0pt}
	\begin{tabularx}{\columnwidth}{
		@{}l>{\centering\arraybackslash}X>{\raggedright\arraybackslash}X@{}}
		\toprule
		System & Frontier grid & Main-table setting \\
		\midrule
		Baseline
		& -- & Uncompressed FP16 \\
		PLAID
		& $b\in\{1,2,4\}$ & $b=1$ \\
		H-Pool
		& $p\in\{2,4,8,16,32\}$ & $p=4$ \\
		SSR-Tok
		& $K\in\{4,8,16,32\}$ & $K=32$ \\
		Stored-Dense
		& -- & Matched ReLI access \\
		\bottomrule
	\end{tabularx}
	\caption{Baseline Sweeps and Main-Table Settings}
	\label{tab:appendix_baseline_settings}
\end{table}

\noindent\textbf{Selection protocol.}\enspace
Table~\ref{tab:appendix_baseline_settings} separates the complete
quality--storage grids from the representative settings in Table~\ref{tab:main_comparison}.
PLAID uses the most compact evaluated setting, H-Pool uses the prior
$p=4$ quality-preserving setting, and SSR-Tok uses its reported $K=32$
setting. For ReLI, we select the onset of the V1 quality plateau, giving
$K_r=16$ for ColQwen2.5 and $K_r=32$ for the other backbones at $K_a=8$ and
$M=100$.
Stored-Dense inherits the corresponding ReLI access configuration and has no
independent recovery budget. All selected configurations are transferred to
V2 without further tuning.

\noindent\textbf{ViDoRe storage accounting.}\enspace
In Figure~\ref{fig:quality_storage_frontiers}, compression is the dense baseline's corpus
size divided by the method's corpus size for the same backbone and suite.
For Dense, PLAID, and H-Pool we use the measured corpus bytes. For SSR-Tok
and ReLI we estimate corpus bytes under a common fixed-slot format.
For $T$ page tokens, the estimates are $bTK+C$ for SSR-Tok and
$bTK_r+C+A$ for ReLI. Here $C$ counts page boundaries and page IDs, and
$A$ counts ReLI's page-access index at $K_a=8$. The SSR-Tok estimate
assumes exhaustive scoring of the stored codes and excludes the auxiliary
inverted-index structures used by our adapted implementation.
Both estimates exclude fixed model weights.

The plotted curves use $b=4$ bytes per slot (a 16-bit latent ID and an
FP16 value) and a dictionary of 16,384 features. ReLI stores FP16 values
natively. SSR-Tok's nDCG@5 comes from its original FP32 evaluation. As a
sensitivity check, we retain the same retrieval scores and count 6 bytes
per slot (the same ID and an FP32 value) for both methods. Under either
estimate, 24 of the 32 SSR-Tok points have a ReLI setting with both higher
nDCG@5 and fewer corpus bytes in the same panel. Adding the fixed model
weights gives 20 of 32 with 4-byte slots and 21 of 32 with 6-byte slots.

Table~\ref{tab:main_comparison} uses the same 4-byte code slots for both methods.
For SSR-Tok, the serving estimate adds the query encoder to the $K=32$
corpus estimate. ReLI's recorded serving footprint includes its native
codes, page-access index, page metadata, and encoder and decoder.
Latency is measured with each system's native implementation.

Table~\ref{tab:supp_reli_storage_breakdown} splits ReLI's serving footprint in
Table~\ref{tab:main_comparison} into fixed SAE parameters, the page access index, and
recovery codes.

\begin{table}[t]
	\centering
	\small
	\setlength{\tabcolsep}{5pt}
	\begin{tabular}{@{}llrrrr@{}}
		\toprule
		Backbone & Suite & SAE & \makecell[r]{Access\\index} & \makecell[r]{Recovery\\codes} & Total \\
		\midrule
		ColQwen2.5  & V1 & 12.65  & 44.55 & 321.63     & 378.84     \\
		            & V2 & 12.65  & 29.90 & 218.64     & 261.19     \\
		Argus-9B    & V1 & 100.74 & 36.52 & 1{,}059.20 & 1{,}196.46 \\
		            & V2 & 100.74 & 23.49 & 650.05     & 774.28     \\
		Nemotron-4B & V1 & 251.74 & 17.42 & 652.85     & 922.01     \\
		            & V2 & 251.74 & 11.30 & 440.05     & 703.10     \\
		Nemotron-8B & V1 & 402.75 & 19.25 & 652.85     & 1{,}074.84 \\
		            & V2 & 402.75 & 12.60 & 440.05     & 855.40     \\
		\bottomrule
	\end{tabular}
	\caption{ReLI serving footprint in decimal MB, matching Table~\ref{tab:main_comparison}.
		SAE comprises the FP32 query-side encoder and the FP16 decoder. Recovery codes
		include 16-bit indices, FP16 values, page offsets, page IDs, and metadata.
		Components may not sum exactly due to rounding.}
	\label{tab:supp_reli_storage_breakdown}
\end{table}

For Nemotron-4B on V1, 1-bit PLAID's serving files comprise a 7\,MB candidate
index, 1,673\,MB of compressed token codes, and 367\,MB for the codebook and
other parameters. The corresponding ReLI components in
Table~\ref{tab:supp_reli_storage_breakdown} are 17, 653, and 252\,MB. ReLI uses a
larger candidate index and less than half as much token storage. In a separate
run on one RTX PRO 6000 GPU, we timed decoding alone for identical pages and
tokens, from GPU-resident codes to normalized vectors. At a 100-page cap, ReLI
($K_r=32$) decodes $6.64\times$ faster than 1-bit PLAID.

\section{Additional Experimental Analyses}
\label{app:additional_analyses}

\subsection{Representation-Role Controls}
\label{app:representation_role_controls}

\begin{table*}[t]
	\centering
	\small
	\setlength{\tabcolsep}{3pt}
	\renewcommand{\arraystretch}{1.08}
	
		\begin{tabular*}{\textwidth}{@{\extracolsep{\fill}}lrrr>{\columncolor{gray!10}[\tabcolsep][0pt]}rrr@{}}
			\toprule
			\multicolumn{7}{@{}l}{\textbf{(a) Full-corpus matching paths}} \\
			Backbone
			& $K$
			& Direct Sparse
			& Decode Both
			& \makecell{Original Query +\\Decoded Pages}
			& Baseline
			& \makecell{Decoded $-$ Direct\\(pp) [95\% CI]} \\
			\midrule
			\addlinespace[1pt]
			\multicolumn{7}{@{}l}{\textit{ViDoRe V1}} \\
			ColQwen2.5
			& 16 & 87.19 & 88.65 & 89.12 & 89.59
			& $+1.45\;[0.95,1.98]$ \\
			Argus-9B
			& 32 & 89.51 & 91.34 & 92.05 & 92.54
			& $+1.84\;[1.32,2.41]$ \\
			Nemotron-4B
			& 32 & 89.79 & 90.57 & 91.07 & 91.61
			& $+0.78\;[0.39,1.16]$ \\
			Nemotron-8B
			& 32 & 91.08 & 91.76 & 91.96 & 92.71
			& $+0.67\;[0.34,1.02]$ \\
			\cmidrule(r){1-1}\cmidrule(l){2-7}
			\textit{Equal-backbone mean}
			& -- & 89.39 & 90.58 & 91.05 & 91.61
			& $+1.18\;[0.96,1.41]$ \\
			\midrule
			\addlinespace[1pt]
			\multicolumn{7}{@{}l}{\textit{ViDoRe V2}} \\
			ColQwen2.5
			& 16 & 54.07 & 59.40 & 59.76 & 60.81
			& $+5.33\;[3.74,6.95]$ \\
			Argus-9B
			& 32 & 53.74 & 66.39 & 68.11 & 69.15
			& $+12.65\;[10.62,14.68]$ \\
			Nemotron-4B
			& 32 & 61.27 & 64.25 & 65.02 & 64.46
			& $+2.98\;[1.70,4.36]$ \\
			Nemotron-8B
			& 32 & 61.56 & 64.85 & 65.52 & 65.39
			& $+3.29\;[1.70,4.78]$ \\
			\cmidrule(r){1-1}\cmidrule(l){2-7}
			\textit{Equal-backbone mean}
			& -- & 57.66 & 63.72 & 64.60 & 64.95
			& $+6.06\;[5.25,6.90]$ \\
		\end{tabular*}\par

	\begin{tabular*}{\textwidth}{@{\extracolsep{\fill}}lrrrrrr@{}}
		\addlinespace[4pt]
		\multicolumn{7}{@{}l}{\textbf{(b) Sparse candidate access}} \\
		Backbone
		& \makecell{Stored-Dense\\nDCG@5}
		& \makecell{$\Delta$ vs. Baseline\\(pp)}
		& \makecell{Stored-Dense $-$ ReLI\\(pp) [95\% CI]}
		& \makecell{Recall@100\\(\%)}
		& \makecell{Speedup\\($\times$)}
		& \makecell{Compression\\($\times$)} \\
		\midrule
		\addlinespace[1pt]
		\multicolumn{7}{@{}l}{\textit{ViDoRe V1}} \\
		ColQwen2.5
		& 89.57 & $-0.01$ & $+0.45\;[-0.00,0.94]$ & 98.67 & 4.80 & 0.96 \\
		Argus-9B
		& 92.50 & $-0.04$ & $+0.47\;[0.11,0.85]$ & 98.61 & 6.21 & 0.99 \\
		Nemotron-4B
		& 91.51 & $-0.09$ & $+0.50\;[0.10,0.90]$ & 98.58 & 6.32 & 0.99 \\
		Nemotron-8B
		& 92.69 & $-0.02$ & -- & 98.62 & 6.51 & 0.99 \\
		\midrule
		\addlinespace[1pt]
		\multicolumn{7}{@{}l}{\textit{ViDoRe V2}} \\
		ColQwen2.5
		& 60.46 & $-0.35$ & $+0.77\;[-0.61,2.14]$ & 91.58 & 7.45 & 0.96 \\
		Argus-9B
		& 68.81 & $-0.33$ & $+0.90\;[-0.13,1.97]$ & 92.25 & 10.15 & 0.99 \\
		Nemotron-4B
		& 64.46 & $0.00$ & $-0.63\;[-1.99,0.72]$ & 91.83 & 10.22 & 0.99 \\
		Nemotron-8B
		& 65.39 & $0.00$ & -- & 92.40 & 10.43 & 0.99 \\
		\bottomrule
	\end{tabular*}
	
		\caption{
			Representation-role controls.
			(a) compares direct Sparse MaxSim, Dense MaxSim after decoding both sides, Dense MaxSim between original query tokens and decoded page tokens, and the uncompressed Baseline at the listed recovery budget $K$.
			(b) reports the Stored-Dense control at $M=100$, which reranks ReLI's sparse shortlist using the original stored dense page tokens.
			Stored-Dense $-$ ReLI compares the Table~\ref{tab:main_comparison} runs on identical shortlists and thus isolates the effect of reconstruction; it is omitted for Nemotron-8B, whose two runs used different shortlists.
			Scores use the 0--100 scale, and deltas are computed from unrounded values.
		Confidence intervals use 10,000 paired query-level bootstrap samples, with queries resampled within each dataset and datasets weighted equally.
		The mean rows also weight backbones equally.
		Candidate Recall@100 follows the same dataset aggregation.
		Speedup and compression are Baseline-to-Stored-Dense latency and storage ratios, respectively.
		Shading marks ReLI's matching path.
	}
	\label{tab:representation_role_controls}
\end{table*}

\noindent\textbf{Full-corpus matching paths.}\enspace
Table~\ref{tab:representation_role_controls} separates the effects of decoding
the sparse codes, retaining the original dense query, and reconstructing page
tokens. Decoding both sides improves nDCG@5 for every backbone on both suites,
and all eight paired intervals exclude zero. Retaining the original query adds
another $0.47$ points on V1 and $0.88$ points on V2 in the equal-backbone
average. The resulting average gaps to the Baseline are $0.56$ and $0.35$
points.
For Nemotron-4B, the gain persists with a retrained standard Top-$K$ SAE.
Decoding both the query and page codes before MaxSim improves nDCG@5 over
direct sparse matching of the same codes by 1.31 points on V1
(paired 95\% CI $[0.74, 1.91]$) and 4.12 points on V2 ($[2.33, 5.64]$).

For the retrained BA + EGR SAE on Nemotron-4B, the active decoder atoms are
nonorthogonal, so direct sparse matching omits terms that contribute to the
decoded inner product.
Across 15,670 ViDoRe query--page pairs, the mean Pearson correlation with the
original dense token similarities was 0.41 for direct matching of
$\ell_2$-normalized sparse codes, 0.92 after decoding both query and page codes,
and 0.98 with the original query and decoded pages.

\noindent\textbf{Sparse candidate access.}\enspace
Stored-Dense differs from the Baseline by at most $0.35$ nDCG@5 points. Candidate
Recall@100 ranges from $91.58\%$ to $98.67\%$, with
$4.80\times$--$10.43\times$ speedups. Its
$0.96\times$--$0.99\times$ compression corresponds to a complete serving
footprint $1\%$--$4\%$ above the Baseline. These controls support
sparse codes for corpus access and decoded page tokens for final matching. ReLI
avoids the dense corpus store by decoding only shortlisted pages.

\begin{figure*}[t]
	\centering
	\includegraphics[width=\textwidth]{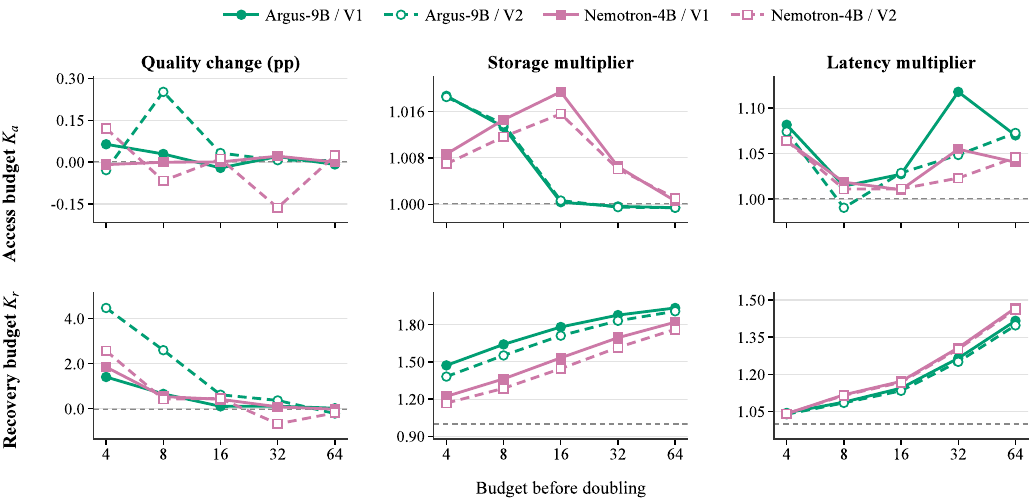}
	\caption{
		Argus-9B and Nemotron-4B backbone--suite profiles underlying the access- and recovery-budget analysis.
			Rows double $K_a$ or $K_r$, while columns report the change in nDCG@5, complete serialized serving-footprint ratio, and latency ratio.
			Each curve represents one backbone--suite unit.
			At each transition, the curve reports the median over the same fixed values of the other budget.
		Storage and latency ratios divide the values after doubling by those before doubling.
		The horizontal axis gives the budget before doubling.
		The two rows use separate vertical scales to show within-role variation.
	}
	\label{fig:supp_ka_kr_unit_profiles}
\end{figure*}

\subsection{Access and Recovery Budget Details}
\label{app:budget_details}

\noindent\textbf{Unit-level trends.}\enspace
Figure~\ref{fig:supp_ka_kr_unit_profiles} separates the four units aggregated
in Figure~\ref{fig:ka_kr_marginal_effects}. Doubling $K_a$ leaves the quality change near 0 points
and the storage ratio near $1\times$, with modest latency variation. Doubling
$K_r$ increases storage and latency for every unit. Later recovery-budget
doublings yield much smaller or negative quality changes. Within each backbone,
V1 and V2 have closely aligned cost profiles. The largest early quality gains
occur on V2, particularly for Argus-9B.

\subsection{Corpus-Size Scaling}
\label{app:corpus_size_scaling}

\begin{figure*}[t]
	\centering
	\includegraphics[width=\textwidth]{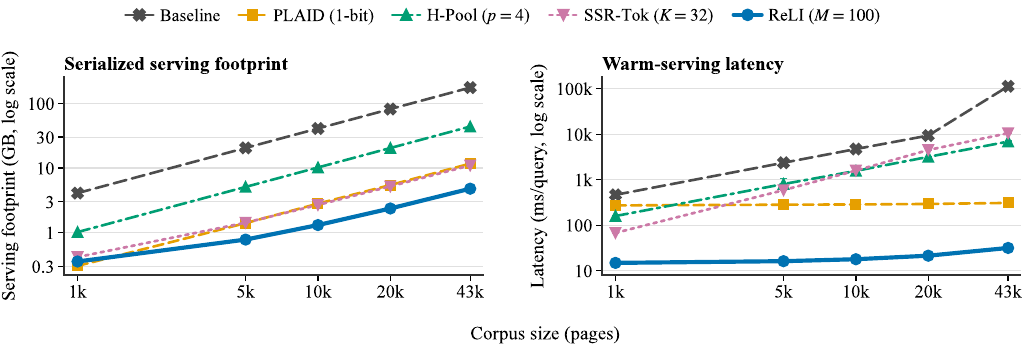}
	\caption{
		Corpus-size scaling uses Nemotron-4B on nested English MIRACL-VISION corpora of 1,000--42,971 pages.
		We compare the Baseline, 1-bit PLAID, H-Pool ($p=4$), SSR-Tok ($K=32$), and ReLI.
		Storage is the complete serving footprint in each system's recorded serialization.
		ReLI uses $K_a=8$, $K_r=32$, and $M=100$.
		Latency is the median of three warm-serving repeats on a fixed set of 100 queries.
		Error bars span the repeat range.
	}
	\label{fig:supp_large_corpus_scaling}
\end{figure*}

Figure~\ref{fig:supp_large_corpus_scaling} reports complete serving footprint
and warm-serving latency at five corpus sizes. Across a $42.97\times$ increase
in corpus size, ReLI latency grows $2.13\times$, from 14.84 to 31.61 ms/query.
Baseline latency grows $242.70\times$, from 465.16 ms/query to 112.89 s/query.
The complete ReLI serving footprint reaches 4.78 GB at 42,971 pages,
corresponding to $36.71\times$ compression relative to the Baseline. H-Pool
reduces absolute cost through token pooling; its storage and latency continue
to grow with corpus size. ReLI caps dense reconstruction at $M=100$ and
remains the lowest-latency system at all five scales.

Fixing $M$ understates the cost of maintaining quality as the corpus grows.
Table~\ref{tab:supp_miracl_quality_target} instead reports the smallest tested
$M$ that keeps ReLI within 0.5 nDCG@5 points of the baseline at each corpus size.

\begin{figure}[t]
		\centering
		\includegraphics[width=\columnwidth]{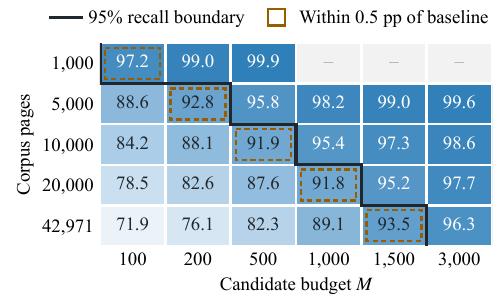}
		\caption{Candidate Recall@$M$ (\%) for ReLI with Nemotron-4B on the
			nested MIRACL-VISION subsets of Table~\ref{tab:supp_miracl_quality_target},
			computed on all 447 queries. The solid line separates budgets below 95\% recall
			from those at or above it. Dashed boxes mark the budgets in
			Table~\ref{tab:supp_miracl_quality_target} that meet the 0.5-point quality
			target. Budgets of 1,000 or more were not tested at 1,000 pages.}
		\label{fig:supp_miracl_recall}
\end{figure}

Figure~\ref{fig:supp_miracl_recall} shows candidate recall over the same budget grid.
The smallest tested budget with at least 95\% recall grows from 100 at 1,000 pages
to 3,000 at 42,971 pages, or about 7\%--10\% of the corpus.
For subsets of 5,000 pages or more, the 0.5-point quality target in
Table~\ref{tab:supp_miracl_quality_target} is met before Recall@$M$ reaches 95\%.

To separate the two sources of loss on the full corpus, we also rerank ReLI's
candidates with the stored dense page tokens, as in the Stored-Dense control.
At $M=100$, the 4.47-point gap to the baseline splits into 3.89 points from
candidate retrieval (Stored-Dense 63.03 vs.\ 66.92) and 0.58 points from
reconstruction (ReLI 62.45; paired 95\% CI $[0.06, 1.12]$). At $M=1{,}500$,
the gap falls to 0.24 points, with 0.02 from candidate retrieval and 0.22 from
reconstruction ($[-0.09, 0.54]$).

\begin{figure}[t]
	\centering
	\includegraphics[width=\columnwidth]{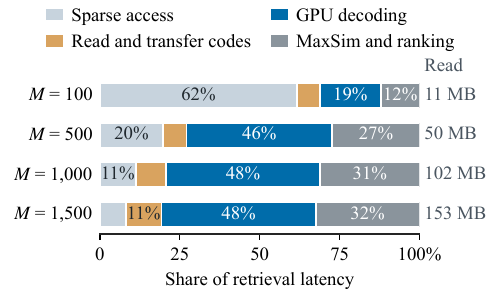}
	\caption{Composition of ReLI's retrieval latency on the full English
		MIRACL-VISION corpus with Nemotron-4B, from a run with per-stage timing on
		one RTX PRO 6000 GPU. Shares are of end-to-end retrieval latency; the right
		column gives the recovery codes read per query. Segments below 10\% are not
		labeled.}
	\label{fig:supp_miracl_latency_breakdown}
\end{figure}

At larger candidate budgets, decoding accounts for the largest share of
retrieval latency (Figure~\ref{fig:supp_miracl_latency_breakdown}). In a run with
per-stage timing on one RTX PRO 6000 GPU, the decoding share rises from 19\% at
$M=100$ to 48\% at $M=1{,}500$, while reading and transferring recovery codes
accounts for roughly 7\%--11\% across budgets.

\begin{table}[t]
		\centering
		\small
		\begin{tabular}{@{}rrrrr@{}}
			\toprule
			Pages & $M$ & Recall@$M$ & nDCG@5 loss & Latency \\
			\midrule
			1{,}000  & 100     & 97.2\% & 0.19 & $1\times$ \\
			5{,}000  & 200     & 92.8\% & 0.34 & $2.4\times$ \\
			10{,}000 & 500     & 91.9\% & 0.42 & $6.7\times$ \\
			20{,}000 & 1{,}000 & 91.8\% & 0.46 & $11.8\times$ \\
			42{,}971 & 1{,}500 & 93.5\% & 0.24 & $17\times$ \\
			\bottomrule
		\end{tabular}
		\caption{Candidate budgets for Nemotron-4B on nested English MIRACL-VISION subsets.
			Each subset includes all pages judged relevant to any of the 447 evaluation queries.
			Larger subsets add pages in a fixed hash order. At each size we compute nDCG@5
			and Recall@$M$ on all 447 queries and measure latency on the same 100-query subset.
			Loss is the uncompressed baseline's nDCG@5 minus ReLI's on the same subset.
			$M$ is the smallest tested budget with a loss of at most 0.5 points.
			We tested $M\in\{100,200,500\}$ at 1,000 pages and additionally tested
			1,000, 1,500, and 3,000 at each larger size.
			Latency is measured on one RTX PRO 6000 GPU and reported relative to
			14.9\,ms/query at 1,000 pages and $M=100$ in the same run.
			The $2.13\times$ increase in Figure~\ref{fig:supp_large_corpus_scaling}
			comes from a separate run with $M=100$ throughout.}
		\label{tab:supp_miracl_quality_target}
\end{table}

The 10.98\,GB reported for SSR-Tok in Table~\ref{tab:miracl_full_corpus} comprises
10.81\,GB of corpus data and 0.17\,GB of fixed state. This MIRACL implementation
stores each posting as a 4-byte token ID, a 4-byte latent ID, and an FP32 value,
or 12 bytes in total, plus a 4-byte token-to-page entry per token. Because the
run's token count was not recorded, it is not converted to the common format.

\begin{table*}[t]
	\centering
	\small
	\begin{tabular}{@{}lrrrrcc@{}}
		\toprule
		& \multicolumn{2}{c}{Index (MB)} & \multicolumn{2}{c}{Recall@100 (\%)} & \multicolumn{2}{c}{$\Delta$nDCG@5 vs.\ ReLI} \\
		\cmidrule(lr){2-3}\cmidrule(lr){4-5}\cmidrule(l){6-7}
		First stage & V1 & V2 & V1 & V2 & V1 & V2 \\
		\midrule
		ReLI sparse index & 17.42 & 11.30 & 98.27 & 92.47 & -- & -- \\
		Mean-pooled single vector & 34.62 & 23.41 & 96.83 & 86.96 & $-0.58$ $[-0.82,-0.34]$ & $-0.85$ $[-2.20,0.28]$ \\
		H-Pool ($p=32$) & 798.59 & 536.56 & 98.91 & 94.49 & $+0.04$ $[-0.07,0.15]$ & $0.00$ $[-0.12,0.15]$ \\
		\bottomrule
	\end{tabular}
	\caption{Candidate retrieval on ViDoRe with a fixed ReLI reranker (retrained SAE
		for Nemotron-4B, 100 candidates per query). Index size is measured in decimal MB.
		ReLI uses the access-index component in Table~\ref{tab:supp_reli_storage_breakdown}.
		The other two rows use the measured sizes of their serialized vectors, offsets,
		page IDs, and index metadata. All rows share the same recovery codes.
		$\Delta$ is the difference in nDCG@5 after reranking (row minus ReLI), with paired 95\% CIs.}
	\label{tab:supp_first_stage}
\end{table*}

\begin{table}[t]
	\centering
	\small
	\setlength{\tabcolsep}{3pt}
	\begin{tabular}{@{}llrrrr@{}}
		\toprule
		& & \multicolumn{2}{c}{V1} & \multicolumn{2}{c}{V2} \\
		\cmidrule(lr){3-4}\cmidrule(l){5-6}
		Scoring & Pooling & R@100 & nDCG@5 & R@100 & nDCG@5 \\
		\midrule
		BM25        & log-sum & 98.27 & 90.96 & 92.47 & 65.09 \\
		BM25        & sum     & 98.28 & 90.96 & 92.46 & 64.70 \\
		Dot product & log-sum & 95.18 & 89.25 & 77.25 & 62.25 \\
		Dot product & sum     & 95.14 & 89.20 & 77.28 & 62.28 \\
		\bottomrule
	\end{tabular}
	\caption{Candidate-scoring ablation with the retrained Nemotron-4B SAE, the same
		reranker, and $M=100$. The first row is ReLI's default. All rows select query
		features by $w_f\,\mathrm{IDF}_f$. R@100 is Recall@100 in \%. Differences use
		unrounded scores.}
	\label{tab:supp_access_ablation}
\end{table}

\noindent\textbf{Paired comparison with 1-bit PLAID.}\enspace
In a separate run of the full-corpus MIRACL-VISION evaluation in Table~\ref{tab:miracl_full_corpus},
the nDCG@5 difference (ReLI minus 1-bit PLAID) was $+0.13$ points at $M=1{,}000$
(paired 95\% CI $[-0.16, 0.44]$) and $+0.60$ points at $M=1{,}500$
(paired 95\% CI $[0.32, 0.89]$).
Only the interval at $M=1{,}500$ lay entirely above zero.

\noindent\textbf{Comparison with SSR++.}\enspace
The SSR-Tok results in Table~\ref{tab:miracl_full_corpus} use exact full-corpus scoring.
In a separate run on the full English MIRACL-VISION corpus, we compared ReLI with
the official coarse-to-fine SSR++ pipeline~\cite{SSR}, using the same Nemotron-4B
embeddings on one RTX PRO 6000 GPU. With 1,500 candidates for both systems, ReLI
scores 10.9 nDCG@5 points higher at $1.4\times$ the retrieval latency of SSR++.
With 100 candidates for ReLI and 2,000 for SSR++, ReLI scores 6.3 points higher
and runs $6.7\times$ faster.

\subsection{Isolating the Effect of Evidence Weighting}

In Table~\ref{tab:boundary_egr_ablation}, BA + Uniform tests whether extra reconstruction
terms help on their own. For Nemotron-4B, the backbone used throughout this
section, its paired difference from BA is $+0.06$ nDCG@5 points on V1
(95\% CI $[-0.18, 0.30]$) and $-0.05$ on V2 ($[-0.36, 0.26]$), so neither
suite shows a reliable change.

In a separate $2\times2$ training ablation, we varied token
sampling and reconstruction weighting independently. Each cell gives
nDCG@5 on ViDoRe V1 and V2, respectively.

\begin{center}
	\small
	\begin{tabular}{@{}lcc@{}}
		\toprule
		Token sampling & Uniform weights & Evidence weights \\
		\midrule
		Uniform        & 90.40 / 64.08 & 90.78 / 64.82 \\
		Evidence-aware & 90.52 / 64.40 & 90.96 / 65.09 \\
		\bottomrule
	\end{tabular}
\end{center}

With uniform sampling, evidence weighting increased nDCG@5 by $0.38$ points
on V1 (paired 95\% CI $[0.11, 0.65]$) and $0.74$ points on V2
(paired 95\% CI $[0.25, 1.24]$). With evidence-aware sampling held fixed,
the corresponding gains were $0.44$ and $0.69$ points.

\subsection{Variation across Training Seeds}

We trained the SAE for the full Nemotron-4B ReLI model (BA + EGR) with
three different random seeds. We report ViDoRe nDCG@5 at $M=100$ for each run.

\begin{center}
	\small
	\begin{tabular}{@{}lrr@{}}
		\toprule
		SAE training run & ViDoRe V1 & ViDoRe V2 \\
		\midrule
		Original (Table~\ref{tab:main_comparison}) & 91.01 & 65.10 \\
		First retraining      & 90.96 & 65.09 \\
		Second retraining     & 91.14 & 64.99 \\
		\midrule
		Range (max $-$ min)   &  0.18 &  0.11 \\
		\bottomrule
	\end{tabular}
\end{center}

\subsection{Candidate Retrieval with a Fixed Reranker}

Using a retrained ReLI SAE with the frozen Nemotron-4B backbone, we varied only
how the first stage selected 100 candidate pages per query. We compared ReLI's
sparse page index, one mean-pooled vector per page, and H-Pool with $p=32$.
All three methods use the same stored ReLI recovery codes, decoder, and MaxSim
reranker, so Table~\ref{tab:supp_first_stage} compares only the first-stage indices.
The single-vector index is about twice the size of ReLI's and yields lower
Recall@100 and nDCG@5 on both suites. Its nDCG@5 loss is significant on V1 only.
H-Pool gives slightly higher recall and comes within 0.04 nDCG@5 points of ReLI
after reranking, with an index about 46--47 times the size of ReLI's.

Table~\ref{tab:supp_access_ablation} varies the two choices in candidate scoring.
With log-sum pooling, replacing BM25 with a dot product lowers Recall@100 by
3.09 percentage points on V1 and 15.22 on V2, and lowers nDCG@5 after reranking
by 1.71 and 2.84 points, respectively. With BM25, replacing log-sum pooling
with a plain sum changes nDCG@5 by 0.00 points on V1 and $-0.38$ on V2.

\begin{figure*}[!t]
	\centering
	\includegraphics[width=\textwidth]{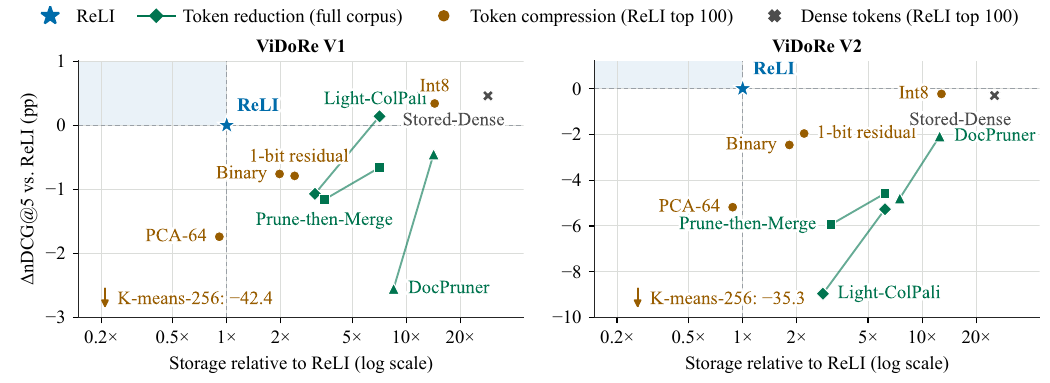}
	\caption{Quality and storage of alternative page representations relative to
		ReLI with Nemotron-4B on ViDoRe (retrained setup; ReLI scores 90.96 on V1 and
		65.09 on V2). Token-reduction methods score the full corpus; each line joins
		two settings of one method, and the right point keeps more tokens
		(Light-ColPali 11\%/25\%, DocPruner 30\%/50\%, Prune-then-Merge $m=4$ and $m=2$).
		Token-compression stores and Stored-Dense rerank ReLI's top-100 shortlist with
		the same MaxSim scorer. Storage is the complete serving footprint relative to
		ReLI. No setting falls in the shaded quadrant, which would be both smaller and
		more accurate than ReLI.}
	\label{fig:supp_quality_storage}
\end{figure*}

\begin{table*}[!t]
	\centering
	\small
	\begin{tabularx}{\textwidth}{@{}l >{\raggedright\arraybackslash}X r c r@{}}
		\toprule
		Dataset & Query & Dense rank & In ReLI's top 100 & ReLI rank \\
		\midrule
		V1 DocVQA & What is on the X axis of this plot? & 5 & Yes & 6 \\
		V2 Biomedical Lectures & What insights can be drawn from the microscopic images regarding tissue synthesis? & 5 & Yes & 8 \\
		V1 DocVQA & What form of communication is used? & 5 & No & -- \\
		\bottomrule
	\end{tabularx}
	\caption{Each failure case was sampled at random within its suite and failure category
		(seed~42). Ranks refer to the relevant page that Dense ranked highest.
		A dash means that the page was absent from ReLI's shortlist.}
	\label{tab:supp_failure_cases}
\end{table*}

\subsection{Reranking the Same Candidate Pages}

For each ViDoRe query we fixed the 100 pages retrieved by ReLI, the original
dense query tokens, and the MaxSim scorer. Figure~\ref{fig:supp_quality_storage}
compares page-token stores for the frozen Nemotron-4B backbone, with the retrained
ReLI SAE above as the reference. Storage ratios use the complete serving footprint.
In a separate run we timed only ReLI, PCA-64, and the 1-bit residual store from precomputed query
tokens to the top five results, with GPU decompression for the residual store.
K-means-256 tests the token quantizer of HPC-ColPali fitted to convergence.

The SPLATE-style control~\cite{splate} uses a separate 1-bit residual
store~\cite{plaid}. Its residual-bucket calibration lowers the default held-out
cap from 50,000 to 6,553 tokens per dataset, the largest sample
\texttt{torch.quantile} accepts for 2,560-dimensional tokens, with centroids
fitted on the original training split. At comparable retrieval latency it
uses 2.39 and 2.20 times ReLI's storage on V1 and V2 and loses 0.79
$[0.36,1.22]$ and 1.96 $[0.56,3.37]$ nDCG@5 points, respectively
(paired 95\% CIs).
PCA-64 uses the same 128 bytes per page token as ReLI and is $1.54\times$
and $1.88\times$ faster, but loses 1.74 $[1.28,2.23]$ and 5.18
$[3.10,7.38]$ points. The corresponding losses for binary coding are
0.76 $[0.38,1.14]$ and 2.46 $[1.17,3.75]$ points.

\FloatBarrier

\subsection{Failure Cases on ViDoRe}

In the Nemotron-4B setup above, Dense retrieved a relevant page in its top five
while ReLI retrieved none in 59 of 3,871 V1 queries (1.5\%) and 31 of 1,152 V2
queries (2.7\%). ReLI's 100-page shortlist contained a relevant page in 47 of the
59 V1 cases and 30 of the 31 V2 cases, so those misses occurred during reranking
and the rest during candidate retrieval.
Conversely, ReLI retrieved a relevant page in its top five while Dense did not
in 25 V1 and 26 V2 queries. Table~\ref{tab:supp_failure_cases} shows examples
of the two failure categories.

\section{Complete Per-Dataset ViDoRe Results}
\label{app:per_dataset_results}


\begin{table*}[!t]
	\centering
	\small
	\setlength{\tabcolsep}{3pt}
	\renewcommand{\arraystretch}{1.08}
	\begin{tabular*}{\textwidth}{@{\extracolsep{\fill}}l*{5}{r}>{\columncolor{gray!10}[\tabcolsep][0pt]}r@{\hspace{10pt}}*{5}{r}>{\columncolor{gray!10}[\tabcolsep][0pt]}r@{}}
		\toprule
		& \multicolumn{6}{c}{\textbf{ColQwen2.5}} & \multicolumn{6}{c}{\textbf{Argus-9B}} \\
		\cmidrule(lr){2-7}\cmidrule(l){8-13}
		Dataset & Base & PL & H-P & SSR & S-D & ReLI & Base & PL & H-P & SSR & S-D & ReLI \\
		\midrule
		\multicolumn{13}{@{}l}{\textit{ViDoRe V1}} \\[1pt]
		ArXivQA & 89.28 & 88.75 & 88.68 & 83.74 & \textbf{89.28} & 87.97 & 92.25 & 90.58 & 91.57 & 87.33 & \textbf{92.25} & 91.33 \\
		DocVQA & 64.42 & 63.46 & 63.30 & 58.94 & \textbf{64.17} & 62.92 & 66.71 & 65.35 & \textbf{66.80} & 61.18 & 66.27 & 66.24 \\
		InfoVQA & 92.32 & 91.82 & 91.65 & 90.81 & \textbf{92.39} & 91.60 & 94.40 & 93.53 & 94.07 & 92.19 & \textbf{94.40} & 93.75 \\
		Shift Project & 87.56 & 86.16 & 86.13 & 86.16 & 87.56 & \textbf{87.59} & 93.61 & \textbf{93.68} & 92.49 & 90.23 & 93.61 & 93.07 \\
		SyntheticDocQA--AI & 99.63 & 99.63 & 99.06 & 97.76 & 99.63 & \textbf{100.00} & 99.26 & \textbf{100.00} & 98.76 & 98.52 & 99.26 & 99.63 \\
		SyntheticDocQA--Energy & 95.62 & \textbf{95.65} & 95.39 & 94.52 & 95.62 & 95.54 & 97.76 & 96.50 & 97.26 & 95.52 & \textbf{97.76} & 97.15 \\
		SyntheticDocQA--Government & 95.98 & \textbf{97.34} & 95.52 & 94.47 & 95.98 & 96.65 & 99.26 & 98.15 & 98.89 & 96.29 & \textbf{99.26} & 98.15 \\
		SyntheticDocQA--Healthcare & 97.89 & 96.65 & \textbf{98.76} & 97.89 & 97.89 & 96.39 & 99.63 & 98.76 & 99.26 & 97.59 & \textbf{99.63} & 99.13 \\
		TabFQuAD & 91.05 & 90.28 & \textbf{91.36} & 91.32 & 91.05 & 91.12 & 96.83 & \textbf{96.99} & 96.66 & 93.28 & 96.83 & 96.68 \\
		TAT-DQA & 82.10 & 81.11 & 81.55 & 76.56 & \textbf{82.16} & 81.41 & 85.67 & 84.16 & 84.33 & 80.06 & \textbf{85.73} & 85.14 \\
		\cmidrule(r){1-1}\cmidrule(lr){2-7}\cmidrule(l){8-13}
		\textit{Average} & 89.59 & 89.09 & 89.14 & 87.22 & \textbf{89.57} & 89.12 & 92.54 & 91.77 & 92.01 & 89.22 & \textbf{92.50} & 92.03 \\
		\midrule
		\multicolumn{13}{@{}l}{\textit{ViDoRe V2}} \\[1pt]
		Biomedical Lectures & 61.21 & \textbf{61.47} & 60.43 & 54.76 & 61.23 & 59.75 & 66.97 & 66.46 & 65.65 & 58.52 & \textbf{66.73} & 65.78 \\
		Economics Reports & 56.33 & 55.94 & \textbf{57.08} & 53.38 & 56.33 & 55.68 & 65.49 & 64.17 & 62.62 & 57.58 & \textbf{65.49} & 64.97 \\
		ESG Reports & 56.80 & \textbf{57.65} & 56.19 & 50.30 & 57.26 & 55.25 & 65.19 & 62.82 & 62.17 & 51.90 & \textbf{65.30} & 63.96 \\
		Human-Labeled ESG & 68.90 & \textbf{70.23} & 68.93 & 59.08 & 67.02 & 68.08 & 78.94 & 76.77 & 75.53 & 65.17 & \textbf{77.73} & 76.92 \\
		\cmidrule(r){1-1}\cmidrule(lr){2-7}\cmidrule(l){8-13}
		\textit{Average} & 60.81 & \textbf{61.32} & 60.66 & 54.38 & 60.46 & 59.69 & 69.15 & 67.55 & 66.49 & 58.29 & \textbf{68.81} & 67.91 \\
		\bottomrule
	\end{tabular*}
	\caption{Per-dataset nDCG@5 on ViDoRe V1 and V2 for ColQwen2.5 and Argus-9B, reported on a 0--100 scale. Base, PL, H-P, SSR, and S-D denote Baseline, PLAID, H-Pool, SSR-Tok, and Stored-Dense, respectively. Shaded columns denote ReLI. Bold marks the best non-baseline result in each dataset or suite-average row for each backbone.}
	\label{tab:appendix_per_dataset_colqwen_argus}
\end{table*}

\begin{table*}[!t]
	\centering
	\small
	\setlength{\tabcolsep}{3pt}
	\renewcommand{\arraystretch}{1.08}
	\begin{tabular*}{\textwidth}{@{\extracolsep{\fill}}l*{5}{r}>{\columncolor{gray!10}[\tabcolsep][0pt]}r@{\hspace{10pt}}*{5}{r}>{\columncolor{gray!10}[\tabcolsep][0pt]}r@{}}
		\toprule
		& \multicolumn{6}{c}{\textbf{Nemotron-4B}} & \multicolumn{6}{c}{\textbf{Nemotron-8B}} \\
		\cmidrule(lr){2-7}\cmidrule(l){8-13}
		Dataset & Base & PL & H-P & SSR & S-D & ReLI & Base & PL & H-P & SSR & S-D & ReLI \\
		\midrule
		\multicolumn{13}{@{}l}{\textit{ViDoRe V1}} \\[1pt]
		ArXivQA & 92.08 & 90.47 & \textbf{91.61} & 84.47 & 91.60 & 90.33 & 93.24 & 90.95 & 93.08 & 85.88 & \textbf{93.13} & 91.91 \\
		DocVQA & 67.57 & 64.78 & 65.88 & 56.89 & \textbf{67.30} & 65.91 & 67.51 & 66.42 & 66.66 & 58.09 & \textbf{67.47} & 66.59 \\
		InfoVQA & 93.21 & 92.24 & \textbf{93.13} & 88.21 & 93.04 & 93.10 & 94.53 & 93.93 & 94.14 & 90.91 & \textbf{94.45} & 94.30 \\
		Shift Project & 91.64 & 91.73 & \textbf{92.50} & 81.10 & 91.64 & 91.22 & 92.73 & 92.67 & \textbf{93.10} & 89.18 & 92.73 & 92.12 \\
		SyntheticDocQA--AI & 99.26 & 99.26 & \textbf{99.63} & 98.69 & 99.26 & 98.69 & 100.00 & 99.63 & 99.43 & 98.52 & \textbf{100.00} & 99.63 \\
		SyntheticDocQA--Energy & 96.19 & 96.02 & 95.69 & 93.02 & 96.19 & \textbf{96.26} & 98.26 & 98.06 & 97.89 & 97.28 & \textbf{98.26} & 97.76 \\
		SyntheticDocQA--Government & 98.02 & 97.22 & 97.52 & 93.52 & \textbf{98.02} & 97.09 & 98.89 & \textbf{99.13} & \textbf{99.13} & 97.42 & 98.89 & 98.52 \\
		SyntheticDocQA--Healthcare & 98.15 & \textbf{99.26} & 98.15 & 95.15 & 98.15 & 98.89 & 99.63 & 99.63 & \textbf{100.00} & 99.02 & 99.63 & 99.63 \\
		TabFQuAD & 98.05 & 97.87 & \textbf{98.18} & 93.19 & 98.05 & 97.15 & 97.87 & 97.54 & 97.80 & 93.87 & \textbf{97.87} & 97.83 \\
		TAT-DQA & 81.86 & 79.52 & 81.04 & 73.91 & \textbf{81.86} & 81.51 & 84.44 & 83.60 & 83.62 & 80.37 & \textbf{84.45} & 83.41 \\
		\cmidrule(r){1-1}\cmidrule(lr){2-7}\cmidrule(l){8-13}
		\textit{Average} & 91.61 & 90.84 & 91.33 & 85.82 & \textbf{91.51} & 91.01 & 92.71 & 92.16 & 92.49 & 89.05 & \textbf{92.69} & 92.17 \\
		\midrule
		\multicolumn{13}{@{}l}{\textit{ViDoRe V2}} \\[1pt]
		Biomedical Lectures & 63.98 & \textbf{64.00} & 63.69 & 52.97 & 63.80 & 63.69 & 66.64 & 64.78 & 66.31 & 55.57 & \textbf{66.58} & 66.56 \\
		Economics Reports & 60.88 & 61.70 & 59.80 & 52.87 & 60.94 & \textbf{63.93} & 60.55 & 60.93 & 59.42 & 56.15 & 60.58 & \textbf{63.57} \\
		ESG Reports & 62.08 & 60.55 & 60.78 & 50.30 & \textbf{62.21} & 61.20 & 60.57 & \textbf{61.14} & 60.47 & 54.01 & 60.61 & 60.77 \\
		Human-Labeled ESG & 70.90 & 70.13 & \textbf{71.84} & 64.41 & 70.90 & 71.58 & 73.81 & 72.87 & 72.27 & 64.85 & \textbf{73.81} & 71.42 \\
		\cmidrule(r){1-1}\cmidrule(lr){2-7}\cmidrule(l){8-13}
		\textit{Average} & 64.46 & 64.09 & 64.03 & 55.14 & 64.46 & \textbf{65.10} & 65.39 & 64.93 & 64.62 & 57.64 & 65.39 & \textbf{65.58} \\
		\bottomrule
	\end{tabular*}
	\caption{Per-dataset nDCG@5 on ViDoRe V1 and V2 for Nemotron-4B and Nemotron-8B, reported on a 0--100 scale. Base, PL, H-P, SSR, and S-D denote Baseline, PLAID, H-Pool, SSR-Tok, and Stored-Dense, respectively. Shaded columns denote ReLI. Bold marks the best non-baseline result in each dataset or suite-average row for each backbone.}
	\label{tab:appendix_per_dataset_nemotron}
\end{table*}

Tables~\ref{tab:appendix_per_dataset_colqwen_argus}
and~\ref{tab:appendix_per_dataset_nemotron} report nDCG@5 for every ViDoRe
dataset, pairing two backbones in each table at the operating points used in
Table~\ref{tab:main_comparison}. For each suite average, we first average queries within
each dataset and then weight datasets equally, reproducing the suite-level
values in Table~\ref{tab:main_comparison}. Across the 56 backbone--dataset pairs, ReLI matches
the uncompressed Baseline within one nDCG@5 point in 40 pairs and within two
points in 52. ReLI outperforms SSR-Tok in 53 pairs and ties it in one. For both
Nemotron backbones, Economics Reports accounts for most of the V2 average gain
over the Baseline.

\FloatBarrier

\end{document}